\documentclass[twocolumn,nofootinbib,amsmath,amssymb,aps,prd,balancelastpage,superscriptaddress]{revtex4-1}

\usepackage{graphicx}

\usepackage{epsfig,latexsym}
\usepackage[normalem]{ulem}
\usepackage[usenames]{color}
\RequirePackage{xspace} \allowdisplaybreaks
\usepackage{soul,xcolor}

\usepackage{natbib}
\usepackage{url}
\usepackage{lineno}

\usepackage{bm}
\usepackage{dcolumn}
\usepackage{graphicx}
\usepackage{graphics}
\usepackage[latin1]{inputenc}
\usepackage{latexsym}
\usepackage{rotating}
\usepackage{dsfont}
\usepackage{hyperref}
\usepackage{xspace} % Sensible space treatment at end of simple macros
\usepackage{ulem}
\usepackage{outlines}
\usepackage{enumitem}
\setenumerate[1]{label=\Roman*.}
\setenumerate[2]{label=\Alph*.}
\setenumerate[3]{label=\roman*.}
\setenumerate[4]{label=\alph*.}

\definecolor{darkgreen}{rgb}{0.2,0.7,0.2}

\usepackage{tikz}
\usetikzlibrary{decorations}
\usetikzlibrary{decorations.text}
\usetikzlibrary{arrows}
\tikzset{l/.style={draw=black, line width=1pt}}
\tikzset{s/.style={dashed, draw=black, line width=0.2pt}}
\begin{document}

\newcommand{\nl}{\nonumber\\}

\newcommand{\ans}{ansatz }
\newcommand{\mat}[4]{\left(\begin{array}{cc}{#1}&{#2}\\{#3}&{#4}
\end{array}\right)}
\newcommand{\matr}[9]{\left(\begin{array}{ccc}{#1}&{#2}&{#3}\\
{#4}&{#5}&{#6}\\{#7}&{#8}&{#9}\end{array}\right)}
\newcommand{\matrr}[6]{\left(\begin{array}{cc}{#1}&{#2}\\
{#3}&{#4}\\{#5}&{#6}\end{array}\right)}
\newcommand{\cvb}[3]{#1^{#2}_{#3}}
\def\lsim{\raise0.3ex\hbox{$\;<$\kern-0.75em\raise-1.1ex
e\hbox{$\sim\;$}}}
\def\gsim{\raise0.3ex\hbox{$\;>$\kern-0.75em\raise-1.1ex
\hbox{$\sim\;$}}}
\def\abs#1{\left| #1\right|}
\def\simlt{\mathrel{\lower2.5pt\vbox{\lineskip=0pt\baselineskip=0pt
           \hbox{$<$}\hbox{$\sim$}}}}
\def\simgt{\mathrel{\lower2.5pt\vbox{\lineskip=0pt\baselineskip=0pt
           \hbox{$>$}\hbox{$\sim$}}}}
\def\unity{{\hbox{1\kern-.8mm l}}}
\newcommand{\eps}{\varepsilon}
\def\ep{\epsilon}
\def\ga{\gamma}
\def\Ga{\Gamma}
\def\om{\omega}
\def\omp{{\omega^\prime}}
\def\Om{\Omega}
\def\la{\lambda}
\def\La{\Lambda}
\def\al{\alpha}
\newcommand{\ov}{\overline}
\renewcommand{\to}{\rightarrow}
\renewcommand{\vec}[1]{\mathbf{#1}}
\newcommand{\vect}[1]{\mbox{\boldmath$#1$}}
\def\mcirc{{\stackrel{o}{m}}}
\newcommand{\Dm}{\Delta m}
\newcommand{\dm}{\varepsilon}
\newcommand{\tanb}{\tan\beta}
\newcommand{\nbar}{\tilde{n}}
\newcommand\PM[1]{\begin{pmatrix}#1\end{pmatrix}}
\newcommand{\up}{\uparrow}
\newcommand{\down}{\downarrow}
\def\omE{\omega_{\rm Ter}}
%
%%%%%%%%%%     mauri    %%%%%%%%%%%%%%%%%%%%%%%%%%%%%%%%%

\newcommand{\Dsusy}{{susy \hspace{-9.4pt} \slash}\;}
\newcommand{\DCP}{{CP \hspace{-7.4pt} \slash}\;}
\newcommand{\mc}{\mathcal}
\newcommand{\gr}{\mathbf}
\renewcommand{\to}{\rightarrow}
\newcommand{\gtc}{\mathfrak}
\newcommand{\wh}{\widehat}
\newcommand{\br}{\langle}
\newcommand{\kt}{\rangle}

\newcommand{\Pl}{{\mbox{\tiny Pl}}}
\newcommand{\stat}{{\mbox{\tiny stat}}}
\newcommand{\tot}{{\mbox{\tiny tot}}}
\newcommand{\sys}{{\mbox{\tiny sys}}}
\newcommand{\GW}{{\mbox{\tiny GW}}}
\newcommand{\ny}[1]{\textcolor{blue}{\it{\textbf{ny: #1}}} }
\newcommand{\am}[1]{\textcolor{red}{\it{\textbf{am: #1}}} }

\newcommand{\Hor}{{\mbox{\tiny H}}}
\newcommand{\BH}{{\mbox{\tiny BH}}}
\newcommand{\HL}{{\mbox{\tiny HL}}}
\newcommand{\Bondi}{{\mbox{\tiny Bondi}}}
\newcommand{\DM}{{\mbox{\tiny DM}}}
\newcommand{\Rel}{{\mbox{\tiny Rel}}}
\newcommand{\IGM}{{\mbox{\tiny IGM}}}
\newcommand{\ISM}{{\mbox{\tiny ISM}}}
\newcommand{\CMB}{{\mbox{\tiny CMB}}}
\newcommand{\DE}{{\mbox{\tiny DE}}}
\newcommand{\tidal}{{\mbox{\tiny tidal}}}
\newcommand{\nonspin}{{\mbox{\tiny no-spin}}}
\newcommand{\spinalign}{{\mbox{\tiny spin-aligned}}}
\newcommand{\comp}{{\mbox{\tiny comp}}}
\newcommand{\tm}[1]{{\color{blue}TM: #1}}

%%%%%%%%%%%%%%%%%%%%%%%%%%%%%%%%%%%%%%%%%%%%%%%%%%%%%%%%%%

\def\lsim{\mathrel{\mathop  {\hbox{\lower0.5ex\hbox{$\sim$}
\kern-0.8em\lower-0.7ex\hbox{$<$}}}}}
\def\gsim{\mathrel{\mathop  {\hbox{\lower0.5ex\hbox{$\sim$}
\kern-0.8em\lower-0.7ex\hbox{$>$}}}}}
%%%%%%%%%%%%%%%%%%%%%%%%%%%%%%%%%%

\def\nn{\\  \nonumber}
\def\de{\partial}
\def\brf{{\mathbf f}}
\def\bbf{\bar{\bf f}}
\def\bF{{\bf F}}
\def\bbF{\bar{\bf F}}
\def\bA{{\mathbf A}}
\def\bB{{\mathbf B}}
\def\bG{{\mathbf G}}
\def\bI{{\mathbf I}}
\def\bM{{\mathbf M}}
\def\bY{{\mathbf Y}}
\def\bX{{\mathbf X}}
\def\bS{{\mathbf S}}
\def\bb{{\mathbf b}}
\def\bh{{\mathbf h}}
\def\bg{{\mathbf g}}
\def\bla{{\mathbf \la}}
\def\bmu{\mathbf m }
\def\by{{\mathbf y}}
\def\bmu{\mbox{\boldmath $\mu$} }
\def\bsig{\mbox{\boldmath $\sigma$} }
\def\bunity{{\mathbf 1}}
\def\cA{{\cal A}}
\def\cB{{\cal B}}
\def\cC{{\cal C}}
\def\cD{{\cal D}}
\def\cF{{\cal F}}
\def\cG{{\cal G}}
\def\cH{{\cal H}}
\def\cI{{\cal I}}
\def\cL{{\cal L}}
\def\cN{{\cal N}}
\def\cM{{\cal M}}
\def\cO{{\cal O}}
\def\cR{{\cal R}}
\def\cS{{\cal S}}
\def\cT{{\cal T}}
\def\eV{{\rm eV}}
%
%%%%%%%%%%%%%%%%%%%%%%%%%%%%%%%%%%%%%

\title{Scalaron--Higgs Inflation and an Axion-like Mode from Fermion Condensation}

\author{Jinglong Liu}
\email{jinglong\_liu@sjtu.edu.cn}
\affiliation{State Key Laboratory of Dark Matter Physics, Tsung-Dao Lee Institute \& School of Physics and Astronomy,
Shanghai Jiao Tong University, Shanghai 201210, China}

\author{Tucker Manton}
\email{tucker\_manton@ucas.ac.cn}
\affiliation{School of Fundamental Physics and Mathematical Sciences, Hangzhou Institute for Advanced Study,\\
\phantom{}\hspace{0.5cm} University of Chinese Academy of Sciences (HIAS-UCAS), Hangzhou, 310024, China.}

\author{Antonino Marcian\`o}
\email{marciano@fudan.edu.cn}
\affiliation{Center for Field Theory and Particle Physics \& Department of Physics, Fudan University, 200433 Shanghai, China}
\affiliation{Laboratori Nazionali di Frascati INFN, Frascati (Rome), Italy, EU}

%\author{XuanLin Su}
%\email{}
%\affiliation{}

\begin{abstract}
\noindent
Scalaron--Higgs inflation is a well-studied scenario, as both the $R^2$ term and the non-minimal scalar--curvature coupling are generically induced by one-loop quantum corrections in curved spacetime. In this paper, we propose a composite realization in which the Higgs-like scalar emerges dynamically as the radial mode of a fermion condensate coupled to the Wilsonian effective theory of the gravitational conformal factor. Starting from Einstein--Cartan--Holst gravity, integrating out non-propagating torsion induces four-fermion interactions that can support condensation in a selected attractive channel, described by a complex gap field $A \equiv \rho e^{i\gamma^5\theta}$ that shifts the effective curvature coupled to the conformal mode to $R_{\rm eff} = R - \rho^2/(2\lambda M_{\rm Pl}^2)$. Within a restricted local matching ansatz $f(R_{\rm eff}) = R_{\rm eff} + R_{\rm eff}^2/(6M^2)$, the radial condensate acquires a non-minimal curvature coupling and a quartic interaction. Transforming from the Jordan frame to the Einstein frame yields a coupled two-field action on a curved field space with a deformed Starobinsky plateau. We further show how the angular mode of the same fermion condensate can acquire axion-like couplings to gauge and
gravitational fields through axial anomalies.
\end{abstract}

\maketitle

\section{Introduction}
\noindent 
Cosmic inflation---an early period of quasi-de Sitter accelerated expansion---resolves the horizon, flatness, and unwanted-relic problems of hot Big Bang cosmology~\cite{STAROBINSKY198099,Guth:1980zm,Linde:1981mu,Albrecht:1982wi,Linde:1983gd}, while stretching quantum vacuum fluctuations to superhorizon scales to generate the nearly scale-invariant, adiabatic primordial perturbations observed in the cosmic microwave background (CMB) and large-scale structure~\cite{Mukhanov:1981xt,Hawking:1982cz,Starobinsky:1982ee,Guth:1982ec}. Precision CMB measurements from \emph{Planck} ($n_s = 0.9649 \pm 0.0042$ at 68\% CL)~\cite{Planck:2018jri} combined with BICEP/Keck ($r_{0.05} < 0.036$ at 95\% CL)~\cite{BICEP:2021xfz} strongly favor concave, plateau-like potentials over simple monomial models. Despite this observational success, the microphysical origin of inflation and the nature of the inflaton remain unknown.

Two prominent models favored by the quoted data belonging to the same universal attractor class~\cite{Kallosh:2013tua,Galante:2014ifa} are Starobinsky inflation~\cite{STAROBINSKY198099} and non-minimal Standard Model (SM) Higgs inflation~\cite{Bezrukov:2007ep}. In Starobinsky's original semiclassical model, the trace anomaly of conformal matter supports an early de Sitter stage that can evolve into a Friedmann phase with oscillating curvature~\cite{STAROBINSKY198099,Duff1994Weyl}. In the local $f(R) = R + R^2/(6M^2)$ model used here, the curvature-squared term propagates a massive scalar---the scalaron of mass $M$---whose Einstein-frame potential approaches a slow-roll plateau at large field values~\cite{DeFelice:2010aj}. Scalaron--Higgs (mixed Higgs--$R^2$) inflation retains both $R^2$ and the non-minimal coupling $\xi_H h^2 R/2$ of the radial Higgs field $h$~\cite{Salvio:2015kka,Ema:2017rqn,He:2018gyf,Gorbunov:2018llf,Ema:2019fdd,Gundhi:2018wyz}; both operators are generically generated at one loop in curved spacetime~\cite{Barvinsky:1993zg,Steinwachs:2011zs}, and the $R^2$ term raises the unitarity cutoff of pure Higgs inflation to the Planck scale~\cite{Burgess:2009ea,Barbon:2009ya,Ema:2017rqn,Gorbunov:2018llf}. In the Einstein frame, the scalaron and Higgs evolve on a curved two-dimensional field space, where a potential valley attracts the trajectory for electroweak quartic coupling and reproduces the Starobinsky predictions $n_s \simeq 1 - 2/N_*$ and $r \simeq 12/N_*^2$, with $N_*$ the number of $e$-folds from horizon exit to the end of inflation~\cite{He:2018gyf,Gundhi:2018wyz}.

An intriguing microphysical alternative to fundamental scalar fields is dynamical symmetry breaking via fermion condensation~\cite{NambuJonaLasinio1961,BardeenHillLindner1990,Channuie:2011rq,Inagaki:2015fva}. In Einstein--Cartan--Holst (ECH) gravity, integrating out non-propagating spacetime torsion generates universal four-fermion interactions among SM fermions~\cite{PhysRevD.73.044013}, which can support Nambu--Jona-Lasinio (NJL)-type condensation into a macroscopic gap field in a sufficiently attractive channel~\cite{Addazi:2017qus}. In Refs.~\cite{Alexander:2025whu,Alexander:2026jlo}, this mechanism was developed into a double-fermion-sector inflationary model featuring a dynamical waterfall transition and a density-triggered graceful exit caused by an out-of-equilibrium, quasi-static running stage of the gap field. Rather than invoking a second fermion condensate for the inflaton, however, one can naturally attribute this degree of freedom to the Wilsonian renormalization group (RG) flow of the gravitational sector. This inspires us to link fermion-condensate inflation directly to the Wilsonian effective theory of the scalaron: in the condensate model developed below, the radial NJL gap field plays the Higgs-like role in an emergent scalaron--Higgs framework, while its angular phase naturally points toward a composite pseudo-Goldstone or axion-like excitation~\cite{BardeenHillLindner1990,KimCompositeAxion1985}.

The paper is organized as follows. In Sec.~\ref{sec:earlycondensate}, we review torsion-induced NJL condensation in ECH gravity and specify a local gap-field model using loop-motivated potential and kinetic functions. In Sec.~III, we isolate the conformal mode to obtain the shifted effective curvature $R_{\rm eff}$, formulate the local Wilsonian $R_{\rm eff}^2$ truncation in the Jordan and Einstein frames, and study inflation along the condensate valley. We then compare the Friedmann equations in the two frames and show why the tensor spectrum is frame independent. In Sec.~\ref{sec:composite_higgs_axion}, we examine the radial Higgs-like mode and the Peccei--Quinn conditions for the angular phase to realize a composite QCD axion. We conclude in Sec.~\ref{sec:conc}.

\section{Nambu-Jona-Lasinio condensation}
\label{sec:earlycondensate}
\noindent 
The Nambu--Jona-Lasinio (NJL) mechanism generates fermion masses dynamically through fermion condensation~\cite{NambuJonaLasinio1961}. The condensate is described by a gap field, which can act as an inflaton or a spectator field \cite{Addazi:2017qus,Alexander:2025whu,Alexander:2026jlo}. Starting from the Einstein--Cartan--Holst (ECH) action, one can integrate out the non-propagating spacetime torsion by replacing it with its algebraic equation of motion, which generates squared fermion-bilinear terms in the action \cite{PhysRevD.73.044013}. Torsion couples to the total axial current. Here we retain an assumed attractive scalar--pseudoscalar channel with a common gap for the participating fermions; its complete gauge and flavor embedding in the SM remains open.

In analogy with the Nambu--Jona-Lasinio (NJL) model, the gravitationally coupled fermion bilinears condense into a BCS-like state whose dynamics are governed by the macroscopic gap field $A \equiv S + i\gamma^5 P$, where $S$ and $P$ denote the scalar and pseudoscalar components, respectively (see Refs.~\cite{Addazi:2017qus,Alexander:2025whu,Alexander:2026jlo} for detailed discussions). The covariant derivative $\nabla_\mu$ accounts for local Lorentz symmetry, and is compatible with the $SU(3)_C \times SU(2)_L \times U(1)_Y$ gauge symmetry:
\begin{equation}
    \nabla_\mu = \partial_\mu + \frac{1}{8}\omega_\mu^{ab}[\gamma_a, \gamma_b] - i g_s \frac{\lambda^A}{2} G_\mu^A - i g \frac{\tau^I}{2} W_\mu^I - i g' Y B_\mu \,,
\end{equation}
where $\omega_\mu^{ab}$ is the gravitational spin connection, and $G_\mu^A$, $W_\mu^I$, and $B_\mu$ are the strong, weak, and hypercharge gauge bosons, respectively. Since our focus here is on gravitational-sector dynamics, we omit the SM gauge connections in what follows. Defining the auxiliary-field parameter as $m^2=1/(2\lambda)$, we distinguish the fermion determinant from the local effective model adopted below:
\begin{align}
\label{eq:effactionFC}
 S_{\rm det}={}&-\int d^4x\,|e|\,\frac{m^2}{2}A^2
 -i\,{\rm Tr}\ln[i\gamma^\mu\nabla_\mu-A]\notag\\*
 S_{\rm loc}={}&\int d^4x\,|e|\left[-V(A)
 -\frac12 Z_A(A)(\nabla A)^2
 +\mathcal O(\partial^4)\right].
\end{align}
where the trace inside the functional determinant sums over the participating species and internal indices, with $N$ counting degenerate Dirac species including internal multiplicities. The one-loop effective potential incorporating the curvature coupling therefore scales with $N$:
\begin{align}\label{effpotential}
    V(A) = & V_0 + \frac{m^2}{2}A^2 - \frac{N}{(4\pi)^2} \biggl[A^2\Lambda^2 + \Lambda^4\ln\left(1+\frac{A^2}{\Lambda^2}\right) \notag \\ 
    & - A^4\ln\left(1+\frac{\Lambda^2}{A^2}\right)\biggr]\notag \\
    &- \frac{N}{(4\pi)^2}\frac{R}{6}\biggl[-A^2\ln\left(1+\frac{\Lambda^2}{A^2}\right) +\frac{\Lambda^2A^2}{\Lambda^2+A^2}\biggr]\,,
\end{align}
Here $\Lambda$ is the UV cutoff. The potential above uses a sharp
Euclidean momentum cutoff. For the kinetic coefficient of the
local model, we adopt the proper-time expression
\begin{align}
 Z_A(A)=\frac{N}{8\pi^2}
 \int_{1/\Lambda^2}^{\infty}\frac{ds}{s}e^{-s|A|^2}=\frac{N}{8\pi^2}
 \Gamma\!\left(0,\frac{|A|^2}{\Lambda^2}\right).
\end{align}
Here, the incomplete gamma function is defined by
\begin{equation}
\label{eq:incomplete_gamma_definition}
\Gamma(0,x) \equiv \int_x^\infty \frac{dt}{t}e^{-t}.
\end{equation}
For \(x\ll 1\), corresponding to \(|A|^2\ll\Lambda^2\), its small-argument expansion is
\begin{equation}
\label{eq:incomplete_gamma_small_x}
\Gamma(0,x) = -\gamma_{\rm E} -\ln x +x - \mathcal{O}(x^2),
\end{equation}
where \(\gamma_{\rm E}\) is the Euler--Mascheroni constant. Consequently, in the regime \(|A|^2\ll\Lambda^2\),
\begin{align}
\label{eq:ZA_small_field}
Z_A(A) &= \frac{N}{8\pi^2} \left[ \ln\left(\frac{\Lambda^2}{|A|^2}\right) -\gamma_{\rm E} +\frac{|A|^2}{\Lambda^2} -\mathcal{O}\left( \frac{|A|^4}{\Lambda^4} \right) \right].
\end{align}
For completeness, the large-\(x\) asymptotic expansion is
\begin{equation}
\label{eq:incomplete_gamma_large_x}
\Gamma(0,x) \sim \frac{e^{-x}}{x} \left( 1-\frac{1}{x} +\frac{2!}{x^2} -\frac{3!}{x^3} +\cdots \right), \qquad x\gg 1.
\end{equation}

For a spatially homogeneous and slowly varying condensate, we assume that its kinetic energy is subdominant to its effective potential,
\[
\frac{1}{2}Z_A(A)|\dot A|^2 \ll V(A).
\]
Under this adiabatic approximation, the condensate energy density is dominated by $V(A)$.

\section{Scalaron, Higgs and Fermion condensate}
We study how a local curvature-squared term couples the scalaron to the
radial fermion condensate and how this coupling affects the expansion
in the Jordan and Einstein frames.

\subsection{Conformal Mode with Fermion Condensate}
\noindent
In the extreme ultraviolet (UV) regime, the gravitational path integral is sensitive to fluctuations of the conformal factor, hence we will focus on the conformal factor. We isolate the local Weyl mode by writing
\begin{equation}
    g_{\mu\nu}=e^{2\sigma}\bar g_{\mu\nu},
    \qquad
    \sqrt{-g}=e^{4\sigma}\sqrt{-\bar g}.
\end{equation}
For a mostly-plus signature $(-,+,+,+)$, the Einstein--Hilbert action becomes, after discarding a total derivative,
\begin{equation}
    S_{\rm EH}
    =
    \int d^4x\sqrt{-\bar g}\,
    e^{2\sigma}
    \frac{M_{\rm Pl}^2}{2}
    \left[
        \bar R
        +
        6\bar g^{\mu\nu}\partial_\mu\sigma\partial_\nu\sigma
    \right].
    \label{eq:EH_conformal}
\end{equation}
For a homogeneous Lorentzian configuration, the derivative term gives the usual conformal-factor instability.

Parallel to this gravitational conformal sector, the Einstein--Cartan--Holst (ECH) gravity contains a non-dynamical torsion tensor. Integrating out torsion algebraically via its equations of motion induces an effective axial-vector four-fermion interaction. We assume a projection of this interaction onto the attractive scalar and pseudoscalar channels, yielding a Nambu--Jona-Lasinio (NJL) type effective action:
\begin{equation}
    S_{\rm 4f} 
    = 
    \int d^4x \sqrt{-g} \, \lambda \left[ (\bar{\psi}\psi)^2 + (\bar{\psi}i\gamma_5\psi)^2 \right],
\end{equation}
where $\lambda$ is the effective coupling constant with mass dimension $-2$ originating from the torsion sector. This is the start point of the NJL effective potential shown in Sec.\ref{sec:earlycondensate}.

We now apply the local conformal transformation $g_{\mu\nu} = e^{2\sigma}\bar{g}_{\mu\nu}$ to this fermion sector. To preserve the scale invariance of the massless Dirac kinetic term, the fermion fields must transform with a conformal weight of $-3/2$, namely $\psi = e^{-3\sigma/2}\bar{\psi}$. Consequently, the fermion bilinears scale as $\bar{\psi}\psi \propto e^{-3\sigma}$. For the induced Yukawa interactions (e.g., $S\bar{\psi}\psi$) to remain conformally invariant in the rescaled frame, the auxiliary gap field must scale with a conformal weight of $-1$:
\begin{equation}
    A = e^{-\sigma}\bar{A}.
\end{equation}
In the following barred-background expressions, we suppress the bar on the rescaled gap field.

We can now collect the non-derivative algebraic terms proportional to the conformal factor $e^{2\sigma}$. Combining the gravitational curvature term from Eq.~\eqref{eq:EH_conformal} and the bosonized fermion gap potential yields the algebraic action
\begin{equation}
    S_{\rm alg}
    =
    \int d^4x\sqrt{-\bar g}\,
    e^{2\sigma}
    \left[
        \frac{M_{\rm Pl}^2}{2} \bar R
        -
        \frac{A^2}{4\lambda}
    \right].
\end{equation}
Factoring out the overall gravitational coefficient $M_{\rm Pl}^2/2$, we obtain
\begin{equation}
    S_{\rm alg}
    =
    \int d^4x\sqrt{-\bar g}\,
    e^{2\sigma}
    \frac{M_{\rm Pl}^2}{2}
    \left[
        \bar R
        -
        \frac{A^2}{2\lambda M_{\rm Pl}^2}
    \right].
\end{equation}
This explicitly motivates the definition of the shifted effective background curvature
\begin{equation}
    \bar R_{\rm eff} \equiv \bar R - \frac{A^2}{2\lambda M_{\rm Pl}^2}.
    \label{eq:Reff}
\end{equation}
The conformal factor therefore intrinsically couples to the effective background curvature $\bar R_{\rm eff}$, rather than to $\bar R$ alone.

\subsection{Emergent Scalaron-Higgs-like Inflation}
\label{subsec:scalaron_emergent_higgs}

The algebraic action $S_{\rm alg}$ derived above captures the classical, tree-level coupling between the conformal factor and the fermion condensate. Once high-frequency matter and metric fluctuations are integrated out, the Wilsonian effective action for the background metric must contain all generally covariant operators compatible with the remaining symmetries. In four dimensions and at one loop level, the Wilsonian RG results in the
the following terms \cite{BirrellDavies1982, Codello:2008vh}
\begin{equation}
    \begin{aligned}
    &\Gamma_{\rm grav}[\mu] = \int d^4x \sqrt{-g}\left[\frac{M_{\rm Pl}^2}{2}R -\Lambda +\alpha_R(\mu) R^2 \right.\\
    &\left.+\alpha_C(\mu) C_{\mu\nu\rho\sigma}C^{\mu\nu\rho\sigma}+\alpha_E(\mu) E_4 +\alpha_\Box(\mu)\Box R+\cdots \right],
    \label{eq:rg_effective_gravity}
    \end{aligned}
\end{equation}
where $C_{\mu\nu\rho\sigma}$ is the Weyl tensor and
\begin{equation}
    E_4 = R_{\mu\nu\rho\sigma}R^{\mu\nu\rho\sigma} - 4 R_{\mu\nu}R^{\mu\nu} + R^2
\end{equation}
is the Euler density. The homogeneous and isotropic inflationary background
is conformally flat, so $C_{\mu\nu\rho\sigma}=0$. The Weyl-squared term
therefore drops out of the background equations, although it can contribute
to the quadratic action for metric perturbations. At a fixed RG scale
$\mu$, the coefficient $\alpha_E(\mu)$ is constant in spacetime, and the four-dimensional Euler term contributes only a boundary term under metric variation. This is explicit for a spatially flat background with scale factor $a(t)$ and $H=\dot a/a$, where $a^3 E_4=8\,d(a^3 H^3)/dt$. Since $\Box R$ is also a total divergence, $R^2$ is the only curvature-squared term in Eq.~\eqref{eq:rg_effective_gravity} that enters the background equations.

For a constant beta function $\beta_R$, the dimensionless coefficient $\alpha_R(\mu)$ runs as
\begin{equation}
    \mu \frac{d\alpha_R}{d\mu} = \beta_R ,\qquad \alpha_R(\mu) = \alpha_R(\mu_0) + \beta_R \ln\frac{\mu}{\mu_0}.\label{eq:alpha_running}
\end{equation}
A nonzero $\beta_R$ can generate an $R^2$ term along the RG flow even if its coefficient vanishes at a reference scale. At the matching scale $\mu_*$, we take $\alpha_R(\mu_*)>0$ as an independent parameter and write $\alpha_R(\mu_*)=M_{\rm Pl}^2/(12M^2)$ in the Starobinsky normalization, hence we have
\begin{equation}
    \Gamma_{R^2} = \frac{M_{\rm Pl}^2}{2}\int d^4x\sqrt{-g}\left(R + \frac{R^2}{6M^2}\right).
    \label{eq:starobinsky_jordan}
\end{equation}

To discuss the dynamics for inflation, it is convenient to introduce an auxiliary field $\chi$, giving the first-order form of
Eq.~\eqref{eq:starobinsky_jordan}:
\begin{equation}
    \Gamma[\chi,g]=\frac{M_{\rm Pl}^2}{2}\int d^4x\sqrt{-g}
    \left[\left(1+\frac{\chi}{3M^2}\right)R
    -\frac{\chi^2}{6M^2}\right].
    \label{eq:auxiliary_chi}
\end{equation}
At fixed metric its equation of motion is $\chi=R$. We use the dimensionless scalaron variable $\Phi$ and write its Jordan-frame
potential as
\begin{equation}
    \Phi\equiv 1+\frac{\chi}{3M^2},\qquad
    V(\Phi)=\frac{3}{4}M_{\rm Pl}^2M^2(\Phi-1)^2 .
    \label{eq:phi_definition_pure}
\end{equation}

Motivated by Eq.~\eqref{eq:Reff}, we adopt the following restricted matching ansatz in the Jordan frame:
\begin{equation}
    R_{\rm eff}=R_J-\frac{A^2}{2\lambda M_{\rm Pl}^2},\qquad
    f(R_{\rm eff})=R_{\rm eff}+\frac{R_{\rm eff}^2}{6M^2}.
    \label{eq:fr_eff_action}
\end{equation}
The contribution of the square to the Jordan-frame Lagrangian is
\begin{align}
    \frac{M_{\rm Pl}^2}{12M^2}R_{\rm eff}^2
    = \frac{M_{\rm Pl}^2}{12M^2}R_J^2
        -\frac{R_J A^2}{12\lambda M^2} +\frac{A^4}{48\lambda^2 M_{\rm Pl}^2M^2}.
    \label{eq:s_condensate_R}
\end{align}
The mixed term has the form $-\xi R_J A^2/2$ with
$\xi=1/(6\lambda M^2)$.  Since the Hubbard--Stratonovich field $A$
has mass dimension one and $\lambda$ has dimension $-2$, this gives a
dimensionless non-minimal coupling of the type used in scalaron--Higgs inflation~\cite{Gundhi:2018wyz}.  The last term is a quartic in the Jordan-frame Lagrangian.  Stability depends on the full potential, including the fermion determinant.

In the coupled theory the auxiliary-field equation becomes
$\chi=R_{\rm eff}$, so that on shell $\Phi=f'(R_{\rm eff})=1+R_{\rm eff}/(3M^2)$.  We use the branch $\Phi>0$ with $f''=1/(3M^2)>0$. Recovering the gap field's kinetic term and the remaining condensate potential gives the Jordan-frame action:
\begin{equation}
\begin{aligned}
    S_J=\int d^4x\,\sqrt{-g_J} \bigg[&\frac{M_{\rm Pl}^2}{2}\Phi R_J -\frac{Z_A(A)}{2}(\partial A)^2_J \\
    & - V_J(\Phi,A)\bigg], \label{eq:jordan_complete}
\end{aligned}
\end{equation}
where
\begin{equation}
    V_J(\Phi,A)=V(\Phi)+\frac{\Phi A^2}{4\lambda} +V_{\rm NJL}(A).
    \label{eq:VJ_phi_A}
\end{equation}
Here $(\partial A)^2_J=g_J^{\mu\nu}\partial_\mu A\partial_\nu A$. We denote by $V_{\rm NJL}$ the remaining curvature-independent
fermion potential, which means 
\begin{equation}
    \begin{aligned}
        V_{\rm NJL}(A) = & V_0 - \frac{N}{(4\pi)^2} \biggl[A^2\Lambda^2 + \Lambda^4\ln\left(1+\frac{A^2}{\Lambda^2}\right) \\ 
        & - A^4\ln\left(1+\frac{\Lambda^2}{A^2}\right)\biggr].
        \label{eq:NJLflat}
    \end{aligned}
\end{equation}
In the present truncation, we neglect the additional
curvature-dependent correction from the fermion determinant
in Eq.~\eqref{effpotential}, which is subdominant in the
gravitational sector for the parameter range considered here.

\subsection{From the Jordan Frame to the Einstein Frame}
\label{subsec:frame_transformation}

The action given in the previous section is in Jordan-frame. To transform to the Einstein frame, we seek a metric for which the Ricci scalar in Eq.~\eqref{eq:jordan_complete} has the constant coefficient $M_{\rm Pl}^2/2$, without a direct coupling of $\Phi$ and $R$. Under $g^E_{\mu\nu}=\Omega^2 g^J_{\mu\nu}$, the volume element transforms with $\Omega^{-4}$ and the $R_E$ term in $R_J$ transforms with $\Omega^2$. The coefficient of $R_E$ is consequently $M_{\rm Pl}^2\Phi/(2\Omega^2)$. On the branch $\Phi>0$ the required transformation and its inverse are
\begin{equation}
    g^E_{\mu\nu}=\Phi\,g^J_{\mu\nu},\qquad
    g^J_{\mu\nu}=\Phi^{-1}g^E_{\mu\nu}.
    \label{eq:weyl_E_full}
\end{equation}
%Thus $\tfrac12\ln\Phi$ measures the rescaling between these two metrics.
Note that the transform above is different from Eq.~\eqref{eq:EH_conformal}. Eq.~\eqref{eq:weyl_E_full} is a transform between Einstein frame and Jordan-frame, while ultraviolet variable $\sigma$ in Eq.~\eqref{eq:EH_conformal} measures the rescaling relative to the reference metric $\bar g_{\mu\nu}$. 

Under the transform Eq.~\eqref{eq:weyl_E_full}, the curvature transforms according to
\begin{equation}
    R_J=\Phi\left[R_E+3\Box_E\ln\Phi -\frac32(\partial\ln\Phi)^2_E\right].
    \label{eq:R_weyl_full}
\end{equation}
Using $\sqrt{-g_J}=\Phi^{-2}\sqrt{-g_E}$ and discarding the
boundary term from $\Box_E\ln\Phi$ leaves a kinetic term
$-3M_{\rm Pl}^2(\partial\ln\Phi)^2_E/4$.  The canonical scalaron is
therefore
\begin{equation}
    \varphi=\sqrt{\frac32}\,M_{\rm Pl}\ln\Phi .
    \label{eq:canonical_scalaron_full}
\end{equation}
For the gap field, the inverse metric contributes one factor of $\Phi$,
so its kinetic term transforms as
\begin{equation}
    \sqrt{-g_J}\,Z_A(\partial A)^2_J = \sqrt{-g_E}\,\frac{Z_A}{\Phi}(\partial A)^2_E .
    \label{eq:A_kinetic_E}
\end{equation}
The Einstein-frame action is then
\begin{equation}
    \begin{aligned}
    S_E=\int d^4x\,\sqrt{-g_E}\,
    \bigg[&\frac{M_{\rm Pl}^2}{2}R_E-\frac12(\partial\varphi)^2_E \\
    & -\frac{Z_A}{2\Phi}(\partial A)^2_E -V_E(\Phi,A)\bigg],
    \label{eq:complete_E_action}
    \end{aligned}
\end{equation}
where
\begin{align}
    V_E(\Phi,A) =\frac{3}{4}M_{\rm Pl}^2M^2(1-\Phi^{-1})^2+\frac{A^2}{4\lambda\Phi}+\frac{V_{\rm NJL}(A)}{\Phi^2}.
    \label{eq:VE_phi_A_simplified}
\end{align}
The first term of $V_E$ gives the Starobinsky plateau at large $\Phi$, hence
for $A=0$ and $V_{\rm NJL}(0)=0$, one recovers the pure scalaron
potential. A nonzero dynamical gap deforms the potential. If the condensation forms during inflation, one can evaluate the inflation along the valley of $A$ in the potential, similar to the waterfall mechanism in the fermion-condensate-hybrid inflation \cite{Alexander:2025whu,Alexander:2026jlo}. We then impose $\partial_A V_E=0$ and evaluate $V_E$ along the stationary branch $A_\star(\varphi)$.

\subsection{Slow roll conditions}
\label{subsubsec:slow_roll_condensate}
As $\Phi$ decreases during inflation, the minimum of the gap potential
can move away from the origin. For $\lambda>0$, differentiating
Eq.~\eqref{eq:VE_phi_A_simplified} at fixed $\Phi$ gives
\begin{align}
    & \frac{\partial V_E}{\partial A}
    = \frac{A}{2\lambda\Phi^2}\bigl[\Phi-\Phi_c F(x)\bigr], \qquad x=\frac{A^2}{\Lambda^2},\notag\\
    &\Phi_c=\frac{N\lambda\Lambda^2}{2\pi^2},\qquad F(x)=1-x\ln(1+1/x).
    \label{eq:inflation_gap_threshold}
\end{align}
Here $N$ counts the fermionic degrees of freedom in the determinant.
In the valley approximation the gap follows the minimum
\[
 \frac{A_\star(\Phi)}{\Lambda}=
 \begin{cases}
  0, & \Phi\geq\Phi_c,\\
  \sqrt{F^{-1}(\Phi/\Phi_c)}, & 0<\Phi<\Phi_c .
 \end{cases}
\]

On the symmetric branch with $V_0=0$, the Starobinsky potential
and Eq.~\eqref{eq:canonical_scalaron_full} give
\begin{align}
    \epsilon_V&=\frac{4}{3(\Phi-1)^2},\qquad
    \eta_V=\frac{4(2-\Phi)}{3(\Phi-1)^2},\notag\\
    N_*&\simeq\frac34\left[\Phi_*-\Phi_{\rm end} - \ln\!\left(\frac{\Phi_*}{\Phi_{\rm end}}\right)\right].
    \label{eq:inflation_symmetric_roll}
\end{align}
The slow-roll estimate $\epsilon_V=1$ gives
$\Phi_{\rm end}\simeq1+2/\sqrt{3}$. If $\Phi_{\rm end}>\Phi_c$,
condensation occurs after inflation. In this limit $N_*=55$ gives
$\Phi_*\simeq79.1$, $\epsilon_{V*}\simeq2.2\times10^{-4}$ and
$\eta_{V*}\simeq-0.017$.

On the broken branch the condensate changes both the slope of the
potential and the distance travelled by the fields.  Write
$\bar V(\Phi)=V_E(\Phi,A_\star)$ and $x_\star=A_\star^2/\Lambda^2$.
Since $\partial_A V_E=0$ at the minimum, its slope simplifies to
\begin{equation}
 \frac{d\bar V}{d\Phi}=\frac{2}{\Phi^3}
 \bigl[U_0(\Phi-1)-V_0+C\ln(1+x_\star)\bigr],
 \label{eq:inflation_gap_slope}
\end{equation}
where $U_0=3M_{\rm Pl}^2M^2/4$ is the plateau height and
$C=N\Lambda^4/(16\pi^2)$. As the minimum shifts during slow roll,
both the scalaron and the gap field contribute to the kinetic energy.
The kinetic terms in Eq.~\eqref{eq:complete_E_action} define the
canonical distance $\ell$ along the trajectory in field space through
\begin{equation}
    d\ell^2=d\varphi^2+\frac{Z_A(A)}{\Phi}\,dA^2 .
    \label{eq:dell}
\end{equation}
When the gap field follows the minimum adiabatically, we use
Eq.~\eqref{eq:canonical_scalaron_full} to express this distance along
the valley in terms of $\Phi$,
\begin{equation}
 \left(\frac{d\ell}{d\Phi}\right)^2
 =\frac{3M_{\rm Pl}^2}{2\Phi^2}
 +\frac{Z_A(A_\star)}{\Phi}\left(\frac{dA_\star}{d\Phi}\right)^2 .
 \label{eq:inflation_gap_distance}
\end{equation}
Substituting $A=A_\star(\Phi)$ into the action gives the kinetic
term $-\tfrac12 K(\Phi)(\partial\Phi)^2_E$ with
$K=(d\ell/d\Phi)^2$. Variation with respect to $\ell$ gives the
equation of motion, while integrating the Friedmann relation
$d\ell/d\ln a_E=-M_{\rm Pl}\sqrt{2\epsilon_H}$ gives the $e$-folds
after condensation,
\[
 \frac{d^2\ell}{dt_E^2}+3H_E\frac{d\ell}{dt_E}+\bar V'=0,\quad
 \Delta N=\frac{1}{M_{\rm Pl}}\int_{\ell_{\rm end}}^{\ell(\Phi_c)}
 \frac{d\ell}{\sqrt{2\epsilon_H}} .
\]
Here $\epsilon_H\equiv-d\ln H_E/d\ln a_E$ and primes denote
derivatives with respect to $\ell$. In slow roll,
$\epsilon_H\simeq\epsilon_V\ll1$ and $|\eta_V|\ll1$, so that
\begin{align}
 \epsilon_V&=\frac{M_{\rm Pl}^2}{2}
       \left(\frac{\bar V'}{\bar V}\right)^2,\qquad
 \eta_V=M_{\rm Pl}^2\frac{\bar V''}{\bar V},\notag\\
 N_*&\simeq\frac{1}{M_{\rm Pl}^2}
       \int_{\ell_{\rm end}}^{\ell_*}\frac{\bar V}{\bar V'}\,d\ell .
 \label{eq:inflation_gap_roll}
\end{align}

To compare with the CMB, let $\mathcal P_{\mathcal R}(q)$ and
$\mathcal P_T(q)$ denote the dimensionless power spectra of the curvature
and tensor perturbations, respectively. At the pivot scale
$q_*=0.05\,{\rm Mpc}^{-1}$, the scalar amplitude, scalar spectral index
and tensor-to-scalar ratio are defined by
\begin{equation}
 A_s=\mathcal P_{\mathcal R}(q_*),\ n_s-1=\left.\frac{d\ln\mathcal P_{\mathcal R}}{d\ln q}\right|_{q_*}, \ r=\frac{\mathcal P_T(q_*)}{\mathcal P_{\mathcal R}(q_*)}.
\label{eq:inflation_cmb_observables}
\end{equation}
At leading order in adiabatic slow roll we have
\begin{equation}
\begin{aligned}
 A_s&\simeq\frac{V_{E*}}{24\pi^2 M_{\rm Pl}^4\epsilon_{V*}},\\
 n_s&\simeq 1-6\epsilon_{V*}+2\eta_{V*},\\
 r&\simeq16\epsilon_{V*}.
\end{aligned}
\label{eq:inflation_cmb_slow_roll}
\end{equation}
The \emph{Planck} 2018 temperature, polarization and lensing data
give $\ln(10^{10}A_s)=3.044\pm0.014$ and
$n_s=0.9649\pm0.0042$ at 68\% confidence~\cite{Planck:2018vyg}.
The BICEP/Keck analysis gives $r<0.036$ at 95\%
confidence~\cite{BICEP:2021xfz}.

We use the \emph{Planck} result $A_s\simeq2.10\times10^{-9}$ to determine $\alpha_R(\mu_*)$ and then test the resulting $n_s$ and $r$ against these constraints. For illustration, we take
\[
\Lambda=10^{-3}M_{\rm Pl},\qquad N=24,\qquad
k\equiv\frac{\lambda\Lambda^2}{\pi^2}=\frac14
\]
as phenomenological inputs. These choices fix $C=N\Lambda^4/(16\pi^2)\simeq 1.52\times10^{-13}M_{\rm Pl}^4$ and give $\Phi_c=Nk/2=3$ from Eq.~\eqref{eq:inflation_gap_threshold}. We assume that the pivot mode $q_*$ leaves the Hubble radius with $N_*=55$ Einstein-frame $e$-folds before the end of inflation, defined by $\epsilon_H=1$.

For each trial value of $\alpha_R(\mu_*)$, we fix $V_0$ by imposing
$\bar V(\Phi_0)=0$ and $d\bar V/d\Phi|_{\Phi_0}=0$ at the local
minimum with a nonzero gap. For the illustrative evolution, we impose
the stationary-valley constraint and continue $\ell$ and
$d\ell/dt_E$ continuously across $\Phi_c$.
This continuation is a prescription for the reduced one-field model.
Indeed, Eqs.~\eqref{eq:inflation_gap_threshold} and
\eqref{eq:inflation_gap_distance} imply, as
$\delta\equiv\Phi_c-\Phi\to0^+$,
\[
 K_{\rm gap}\equiv\frac{Z_A(A_\star)}{\Phi}
 \left(\frac{dA_\star}{d\Phi}\right)^2
 \sim\frac{N\Lambda^2}{32\pi^2\Phi_c^2\delta}.
\]
The fixed-$\Phi$ radial restoring mass
$m_{\rm rest}^2=(\Phi/Z_A)\partial_A^2V_E|_{A_\star}$ also tends
to zero at this junction. Adiabatic following through the critical
region is therefore not established. A dynamical treatment must
include the independent gap evolution and the covariant entropy and
turning contributions. The transition timing and spectra quoted
below are conditional on this constrained-valley prescription;
we do not calculate entropy-to-curvature transfer through the
transition.

The e-folds after the pivot mode's exiting horizon requires $\Phi_*\simeq77.08>\Phi_c=3$, so the minimum is at $A=0$ at the start of inflation. Since $V_{\rm NJL}(0)=V_0$, the ratio of the residual term $V_0/\Phi_*^2$ to the scalaron potential is only $V_0/[U_0(\Phi_*-1)^2]\simeq7.8\times10^{-8}$. Using $V_{E*}\simeq U_0(1-\Phi_*^{-1})^2$ and $U_0=M_{\rm Pl}^4/[16\alpha_R(\mu_*)]$ in Eq.~\eqref{eq:inflation_cmb_slow_roll} gives
\[
 \alpha_R(\mu_*)\simeq
 \frac{(1-\Phi_*^{-1})^2}{384\pi^2\epsilon_{V*}A_s}.
\]
With $\epsilon_{V*}\simeq2.30\times10^{-4}$, this gives the slow-roll estimate
$\alpha_R(\mu_*)\simeq5.32\times10^8$. We then solve the scalar mode
equation within the valley of the potential and vary $\alpha_R(\mu_*)$ until
$\ln[10^{10}\mathcal P_{\mathcal R}(q_*)]=3.044$. This gives
\[
 \begin{aligned}
 &\alpha_R(\mu_*)\simeq5.52\times10^8,\\
 &U_0\simeq1.13\times10^{-10}M_{\rm Pl}^4,\\
 &V_0\simeq5.12\times10^{-14}M_{\rm Pl}^4 .
 \end{aligned}
\]

For this reduced solution, the ratios of background scales to the
Jordan-frame cutoff at Hubble exit are
$H_J/\Lambda\simeq0.054$ and $\sqrt{R_J}/\Lambda\simeq0.186$.
These ratios do not by themselves establish the validity of the
local gap-field expansion near $A=0$.
Within the prescribed evolution, $\epsilon_H=1$ is reached
$\Delta N\simeq0.780$ $e$-folds after crossing $\Phi_c=3$.
As $\Phi$ decreases to $\Phi_{\rm end}\simeq1.651$, the stationary
gap $A_\star(\Phi)$ rises from zero to
$A_{\star,\rm end}\simeq0.561\Lambda$.
These values characterize the reduced model; the physical onset
and subsequent growth of the condensate require a separate
transition calculation. The scalar and tensor spectra computed
within the same one-field prescription are
\[
 A_s\simeq2.10\times10^{-9},\quad n_s\simeq0.9649,\quad
 r\simeq0.00355,
\]
in agreement with the quoted \emph{Planck} 2018 \cite{Planck:2018jri} and BICEP/Keck constraints \cite{BICEP:2021xfz}. ACT DR6 combinations favor a higher $n_s$ and can place Starobinsky-like predictions under tension, depending on the data combination and $N_*$~\cite{ACTDR6:2025}. A comparison with these combinations and a reheating-based determination of $N_*$ are deferred. Within this constrained-valley calculation, the spectra
on CMB scales are scalaron dominated and only weakly constrain
$N$ and $\lambda$. Deriving these
parameters and $\alpha_R(\mu_*)$ from particle physics requires
identifying the fermions that contribute to $N$ and following the RG
flow of $\lambda$ and $\alpha_R$ to the matching scale. We leave
this analysis to future work.

\subsection{Frame Dependence of Inflationary Dynamics}
\label{subsec:inflationary_frames}
\noindent
The calculation in Sec.~\ref{subsubsec:slow_roll_condensate} uses the
Einstein frame. To compare the same spatially flat background in both
frames, let $H_i=d\ln a_i/dt_i$ for $i=J,E$. The effective equation
of state inferred from the expansion in each frame is
\begin{equation}
 w_{\rm eff}^{(i)}=-1-\frac{2}{3H_i^2}\frac{dH_i}{dt_i}.
 \label{eq:w_plus_one}
\end{equation}
The conformal transformation~\eqref{eq:weyl_E_full} relates the
cosmic times, scale factors and Hubble parameters by
\begin{equation}
 dt_E=\sqrt{\Phi}\,dt_J,\; a_E=\sqrt{\Phi}\,a_J,\;
 \sqrt{\Phi}\,H_E=H_J+\frac{\dot\Phi}{2\Phi},
 \label{eq:hubble_frame_map}
\end{equation}
where a dot denotes $d/dt_J$ throughout this subsection.

For a homogeneous gap with constant phase, the Einstein-frame
action~\eqref{eq:complete_E_action} gives
\begin{align}
 &3M_{\rm Pl}^2H_E^2
 =\frac12\left(\frac{d\varphi}{dt_E}\right)^2
  +\frac{Z_A}{2\Phi}\left(\frac{dA}{dt_E}\right)^2+V_E,\notag\\
 -&2M_{\rm Pl}^2\frac{dH_E}{dt_E}
 =\left(\frac{d\varphi}{dt_E}\right)^2
  +\frac{Z_A}{\Phi}\left(\frac{dA}{dt_E}\right)^2\geq0 .
 \label{eq:rho_plus_p_IR}
\end{align}
In the Jordan frame, variation of Eq.~\eqref{eq:jordan_complete}
gives the Friedmann equations
\begin{align}
 3M_{\rm Pl}^2\Phi H_J^2
 &=\tfrac12 Z_A\dot A^2+V_J-3M_{\rm Pl}^2H_J\dot\Phi ,
 \label{eq:friedmann_J}\\
 -2M_{\rm Pl}^2\Phi\dot H_J
 &=Z_A\dot A^2+M_{\rm Pl}^2(\ddot\Phi-H_J\dot\Phi).
 \label{eq:crossing_condition}
\end{align}
For $\Phi>0$ and $Z_A>0$, $H_E$ cannot increase and
$w_{\rm eff}^{(E)}\geq-1$. In the Jordan frame, the term
$M_{\rm Pl}^2(\ddot\Phi-H_J\dot\Phi)$ can outweigh the positive
gap kinetic term in Eq.~\eqref{eq:crossing_condition} and give
$\dot H_J>0$ (super-inflation). If $\dot H_J$ changes sign,
$w_{\rm eff}^{(J)}$ crosses $-1$ (phantom crossing).
For suitable initial conditions, a transition from $\dot H_J>0$
to $\dot H_J<0$ is already allowed in vacuum $R+R^2$
gravity~\cite{DeFelice:2010aj,AlhoCarloniUggla2016} and has also
been studied with a massive scalar field~\cite{GottloberMullerStarobinsky1991}.

The frame dependence of $w_{\rm eff}$ is consistent with the
invariance of observables when the fields and their couplings are
transformed together~\cite{ChibaYamaguchi2013,Domenech:2015qoa}.
This is particularly simple for the primordial tensor spectrum.
Writing the spatial metric as $a_i^2(\delta_{mn}+h_{mn})$ in each
frame, both conformal time and the transverse traceless
perturbation are unchanged at linear order~\cite{ProkopecWeenink2013},
\begin{equation}
 d\eta=\frac{dt_J}{a_J}=\frac{dt_E}{a_E},\qquad
 h_{mn}^{E}=h_{mn}^{J}.
 \label{eq:tensor_frame_time}
\end{equation}
On the constant-phase background %\sout{\arxivchange{and neglecting the Weyl-squared term in the retained truncation,}}
the quadratic tensor action is
\begin{equation}
 S_T^{(2)}=\frac18\int d\eta\,d^3x\,z_T^2
 \left[(h_{mn}')^2-(\partial_l h_{mn})^2\right],
 \label{eq:tensor_frame_action}
\end{equation}
Here a prime denotes $d/d\eta$. Equation~\eqref{eq:tensor_frame_action}
neglects the Weyl-squared term in
Eq.~\eqref{eq:rg_effective_gravity}. A sufficient low-energy
condition for this truncation is, parametrically,
\[
 \varepsilon_C(q)\equiv
 \frac{|\alpha_C|}{M_{\rm Pl}^2}
 \max\!\left(H_E^2,\frac{q^2}{a_E^2}\right)\ll1,
\]
where $q$ is a comoving wave number. At the pivot, our benchmark
gives $H_{E*}\simeq6.06\times10^{-6}M_{\rm Pl}$, so that
\[
 \frac{|\alpha_C|H_{E*}^2}{M_{\rm Pl}^2}
 \simeq3.7\times10^{-11}|\alpha_C|.
\]
At horizon scales, the corresponding parametric requirement is
$|\alpha_C|\ll2.7\times10^{10}$, up to order-one factors.
In Jordan variables the slow-roll estimate contains
$H_J^2/(\Phi M_{\rm Pl}^2)$, because the effective Planck mass
is $M_{\rm Pl}\sqrt{\Phi}$; the benchmark has
$H_{J*}\simeq5.4\times10^{-5}M_{\rm Pl}$.
For modes initialized inside the Hubble radius, the stronger
momentum-dependent condition $\varepsilon_C(q)\ll1$ must hold
throughout the initialization and evolution interval. We assume
this low-energy restriction in using the truncated tensor action.

The factor $\Phi$ multiplying
$R_J$ in Eq.~\eqref{eq:jordan_complete} gives
\begin{equation}
 z_T=a_JM_{\rm Pl}\sqrt{\Phi}=a_EM_{\rm Pl}.
 \label{eq:tensor_frame_normalization}
\end{equation}
For a polarization tensor normalized to unity, the canonical mode
$v_q=z_T h_q/2$ obeys the same equation in both frames,
\begin{equation}
 v_q''+\left(q^2-\frac{z_T''}{z_T}\right)v_q=0 .
 \label{eq:tensor_frame_mode}
\end{equation}
For the same initial state, both frames therefore yield the same
$\mathcal P_T(q)$. Although super-inflation in Einstein gravity typically leads to a blue tensor spectrum, this inference does not directly apply to the Jordan frame, where the effective Planck mass \(M_{\rm Pl}\sqrt{\Phi}\) evolves with time. The tensor perturbations are governed by the combination \(a_J\sqrt{\Phi}=a_E\). Consequently, a super-inflationary phase in the Jordan frame can coexist with a red tensor spectrum in both frames.

\section{Composite Higgs and Axion}
\label{sec:composite_higgs_axion}
\noindent
The scalar and pseudoscalar channels of the NJL interaction form a
complex order parameter.  In the theory with a nonzero gap, we write
\begin{equation}
    \Phi \equiv S+iP=\rho e^{i\theta},\qquad
    A \equiv S+i\gamma^5P=\rho e^{i\gamma^5\theta},
    \label{eq:gap_polar}
\end{equation}
where $\rho=\sqrt{S^2+P^2}$ and $\theta$ has period $2\pi$.
The chiral invariant that extends the radial quantity $A^2$ in
Eq.~\eqref{eq:s_condensate_R} is $A^\dagger A=\rho^2$.
In the chiral limit the equal-strength scalar and pseudoscalar
four-fermion channels admit an axial rotation.  With the convention
$\psi\to e^{-i\beta\gamma^5/2}\psi$, the gap transforms by
$\theta\to\theta+\beta$, leaving $\bar\psi A\psi$ invariant.
A vacuum with $\rho_0>0$ selects a phase.  Around a parity-even vacuum governed by $\theta =0$, a radial displacement changes the fermion gap, while a phase displacement couples to $\bar\psi i\gamma^5\psi$. The radial displacement is a Higgs-like excitation, and in the limit of an exact global
symmetry, the angular displacement is a Goldstone excitation~\cite{NambuJonaLasinio1961}, providing an axion-like field.

\subsection{The radial Higgs-like excitation}
At leading logarithmic order, the fermion determinant generates a common wave-function renormalization factor \(Z_A(\rho)\) for the scalar and pseudoscalar components of the condensate. Finite contributions to the derivative expansion can distinguish the radial and angular kinetic coefficients. In the following, we retain their common contribution and approximate \(Z_\rho=Z_\theta=Z_A\). With this choice and the rescaling
in Eq.~\eqref{eq:A_kinetic_E}, the field-space line element is
\begin{equation}
 d\ell^2=d\varphi^2+\frac{Z_A(\rho)}{\Phi}
 \left(d\rho^2+\rho^2d\theta^2\right).
 \label{eq:polar_gap_metric}
\end{equation}
The radial normalization and angular scale below are understood
within this kinetic truncation.

The curvature coupling depends only on the modulus,
$R_{\rm eff}=R-\rho^2/(2\lambda M_{\rm Pl}^2)$.  Its square thus induces
$R\rho^2$ and $\rho^4$ in the Jordan-frame action.  Equivalently, the
Einstein-frame potential in Eq.~\eqref{eq:VE_phi_A_simplified} couples
the scalaron to the modulus through $\rho^2/(4\lambda\Phi)$ and
$\Phi^{-2}V_{\rm NJL}(\rho)$.  These terms determine how the condensate
participates in scalaron--Higgs-like inflation.  Since the potential is not apparently dependent on $\theta$, the angular equation admits $\theta={\rm const}$ for zero initial angular velocity, recovering the radial trajectory
used in eq.~\eqref{eq:dell}.

At a stationary broken vacuum $(\Phi_0,\rho_0)$, the canonically normalized
radial fluctuation at fixed scalaron is $h_c=\sqrt{Z_0/\Phi_0}\,\delta\rho$,
where $Z_0=Z_A(\rho_0)$. Its diagonal mass term is
\begin{equation}
    m_{h_c}^2\big|_{\Phi_0}
    =\frac{\Phi_0}{Z_0}
      \left.\frac{\partial^2 V_E}{\partial\rho^2}\right|_0 .
    \label{eq:gap_radial_curvature}
\end{equation}
The radial mode changes the magnitude of the condensate, in
analogy with the Higgs radial direction $\sqrt{2H^\dagger H}$.
The inflationary benchmark does not, however, establish a radial
particle within the low-energy domain of the effective theory.
For its stationary vacuum we find
$\Phi_0\simeq0.99961$, $\rho_0\simeq0.935\Lambda$, and
$Z_0\simeq0.0827$. Equation~\eqref{eq:gap_radial_curvature}
then gives the formal fixed-scalaron curvature estimate
$m_{h_c}|_{\Phi_0}\simeq1.72\Lambda$.
This exceeds the Einstein-frame cutoff
$\Lambda_E=\Lambda/\sqrt{\Phi_0}\simeq\Lambda$ and cannot be
interpreted as a controlled particle-pole prediction of the
two-derivative action. A phenomenologically viable composite
Higgs realization requires a separate parameter and matching
analysis.

To study if the Higgs is the standard model one, we need to embed the model to the electroweak theory. As an example, the top-quark condensation mechanism of Bardeen, Hill and Lindner~\cite{BardeenHillLindner1990} illustrates how such a mode could arise from a composite electroweak doublet. Consider the third-generation quarks $Q_L=(t_L,b_L)^T$ and $t_R$. With $Q_{\rm em}=T_3+Y$, their hypercharges are $1/6$ and $2/3$, respectively. Since $t_R$ is a weak singlet, contracting the color indices in $\bar t_R Q_L$ gives a weak doublet with hypercharge $1/6-2/3=-1/2$. Under $SU(3)_c\times SU(2)_L\times U(1)_Y$,
\begin{equation}
 \bar t_R Q_L=
 \begin{pmatrix}
   \bar t_R t_L\\
   \bar t_R b_L
 \end{pmatrix}
 \sim(\mathbf{1},\mathbf{2},-1/2).
 \label{eq:top_doublet}
\end{equation}
This color singlet has the same gauge quantum numbers as the
conjugate Higgs doublet $\widetilde H=i\sigma_2 H^*$. The neutral
component of the bilinear satisfies
\begin{equation}
 \bar t_R t_L
 =\frac12\bar t(1-\gamma^5)t
 =\frac12\left[\bar t t+i(\bar t\,i\gamma^5 t)\right].
 \label{eq:top_chiral_bilinear}
\end{equation}
This combination of scalar and pseudoscalar bilinears has the
form of $S+iP$ in Eq.~\eqref{eq:gap_polar}. In this embedding,
the neutral part of the Yukawa interaction $-y_t\bar Q_L\widetilde H t_R+\mathrm{h.c.}$ reduces to $-\bar t A t$ upon identifying
\begin{equation}
 S+iP=y_t\widetilde H^0,\qquad \rho=|y_t\widetilde H^0|,
 \label{eq:top_gap_matching}
\end{equation}
where we have written the top-quark Dirac field as \(t=t_L+t_R\).
If the condensate preserves electric charge, its radial excitation
can therefore play the role of a composite Higgs boson. Whether
the torsion-induced interaction is sufficiently attractive in this
channel and yields the observed Higgs mass and couplings remains
an open question.

\subsection{The angular mode and the Peccei--Quinn condition}
In the minimal electroweak embedding of Eq.~\eqref{eq:top_gap_matching}, the condensate phase corresponds to the neutral Goldstone mode of the Higgs doublet, which is absorbed by the \(Z\) boson upon electroweak symmetry breaking. A single composite Higgs doublet therefore leaves no independent angular degree of freedom to serve as a physical axion. Such a degree of freedom may arise from an additional gauge-singlet condensate or from a gauge-invariant relative phase between two fermion condensates. The latter possibility could, in principle, be realized through a double fermion condensation mechanism mediated by the same torsion-induced interaction.

Alternatively, the fermion condensate may originate from a dark sector. If the condensate is a gauge singlet and spontaneously breaks a global axial symmetry, both the radial and angular excitations remain physical, giving rise to a composite Higgs-like scalar and an axion-like pseudoscalar, respectively. A detailed investigation of these scenarios and their possible connections to the Standard Model is beyond the scope of the present work and will be pursued elsewhere.

In what follows, we assume that an independent angular mode survives electroweak symmetry breaking and examine, within our effective theory, the conditions under which the associated Goldstone boson can play the role of a QCD axion. This requires that the axial rotation induce a change in the condensate that cannot be entirely removed by an electroweak gauge transformation. In particular, the physical axion direction must be orthogonal to the Goldstone direction absorbed by the \(Z\) boson. For such a surviving angular mode, the field-space metric in Eq.~\eqref{eq:polar_gap_metric} gives the canonically normalized field near a fixed vacuum
\begin{equation}
    a=F_\theta\,\delta\theta,\qquad
    F_\theta^2=\frac{Z_0\rho_0^2}{\Phi_0}.
    \label{eq:gap_angular_scale}
\end{equation}
Away from the vacuum, the angular kinetic coefficient varies with
both $\rho$ and $\Phi$. At the vacuum, $F_\theta$ fixes the
normalization of $a$, while the curvature of the potential along
the angular direction determines its mass. Since both the chirally
symmetric NJL potential and the coupling to the scalaron depend on
the condensate only through $\rho$, Eq.~\eqref{eq:VE_phi_A_simplified}
gives
\begin{equation}
    m_a^2=\left.\frac{\partial^2 V_E}{\partial a^2}\right|_0
    =\frac{1}{F_\theta^2}
    \left.\frac{\partial^2 V_E}{\partial\theta^2}\right|_0=0 .
    \label{eq:gap_massless_njl}
\end{equation}
The angular excitation is thus a massless Goldstone boson in the
limit of exact axial symmetry.

If this global symmetry is a Peccei--Quinn symmetry with a nonzero
color anomaly~\cite{PecceiQuinn1977,WeinbergAxion1978,WilczekAxion1978},
the phase couples to the gluon topological density. Nonperturbative
QCD effects then generate an axion potential whose curvature at the
minimum gives the axion mass. To test for this anomaly we restore the gluon connection in the fermion determinant of Eq.~\eqref{eq:effactionFC}. At fixed modulus, let $m_f>0$ denote the magnitude of the Dirac gap for each fermion species $f$. The coefficient $n_f$ relates its mass phase $n_f\theta$ to the condensate phase $\theta$. Under the axial shift $\theta\to\theta+\beta$, the left- and right-handed fermions transform as
$\psi_{fL}\to e^{iX_{fL}\beta}\psi_{fL}$ and
$\psi_{fR}\to e^{iX_{fR}\beta}\psi_{fR}$, respectively.
Invariance of the mass term
$-m_f e^{in_f\theta}\bar\psi_{fL}\psi_{fR}+\mathrm{h.c.}$
then fixes $n_f$ to be the difference between the two axial charges,
$n_f=X_{fL}-X_{fR}$. For the gap in Eq.~\eqref{eq:gap_polar},
our convention $\psi_f\to e^{-i\beta\gamma^5/2}\psi_f$ gives
$X_{fL}=1/2$ and $X_{fR}=-1/2$, hence $n_f=1$.

In prescribed gluon and metric backgrounds
$G_\mu^a$ and $g_{\mu\nu}$, the fermion partition function is
\begin{align}
 &Z_\psi[\theta;G,g] =\int {\cal D}\bar\psi\,{\cal D}\psi\,e^{iS_\psi},
 \quad \Gamma_\psi=-i\ln Z_\psi ,\notag\\
 & S_\psi=\sum_f\int d^4x\,\sqrt{-g}\,
 \bar\psi_f\bigl(i\gamma^\mu D_\mu-m_f e^{i n_f\gamma^5\theta}\bigr)\psi_f .
 \label{eq:gap_phase_partition}
\end{align}
Here $D_\mu$ contains the spin and color connections.  Differentiating
with respect to the phase inserts the pseudoscalar density
$P_f=\bar\psi_f i\gamma^5\psi_f$:
\begin{equation}
 \left.\frac{1}{\sqrt{-g}}\frac{\delta\Gamma_\psi}{\delta\theta(x)}
 \right|_{\theta=0}
 =-\sum_f n_f m_f\langle P_f(x)\rangle_{G,g}.
 \label{eq:gap_phase_insertion}
\end{equation}
This response probes information absent from the phase-independent
NJL potential in Eq.~\eqref{effpotential}.

In flat spacetime with a fixed gluon field, the axial Ward identity for
$j_{5f}^{\mu}=\bar\psi_f\gamma^\mu\gamma^5\psi_f$ reads
\begin{equation}
 \partial_\mu\langle j_{5f}^\mu\rangle
 =2m_f\langle P_f\rangle+4T(r_f)\,q_g,\quad
 q_g=\frac{\alpha_s}{8\pi}G^a_{\mu\nu}\widetilde G^{a\mu\nu},
 \label{eq:gap_color_ward}
\end{equation}
where $\widetilde G^{a\mu\nu}=\varepsilon^{\mu\nu\rho\sigma}G^a_{\rho\sigma}/2$
and $\mathrm{tr}_{r_f}(t^at^b)=T(r_f)\delta^{ab}$, with $T({\bf 3})=1/2$.
Substitution in Eq.~\eqref{eq:gap_phase_insertion} gives
\begin{equation}
    \left.
    \frac{1}{\sqrt{-g}}
    \frac{\delta\Gamma_\psi}{\delta\theta}
    \right|_{\theta=0}
    =-\frac12\sum_f n_f
    \partial_\mu\langle j_{5f}^\mu\rangle
    +\left[\sum_f2n_fT(r_f)\right]q_g.
\end{equation}
The first term in above equation gives rise to a derivative coupling between the condensate phase and the axial current. Integrating by parts, we obtain
\begin{equation}
    -\frac12\int d^4x\,\theta \sum_f n_f\partial_\mu\langle j_{5f}^\mu\rangle = \frac12\int d^4x\,(\partial_\mu\theta) \sum_f n_f\langle j_{5f}^\mu\rangle,
\end{equation}
up to a boundary term. For a constant condensate phase, as required in the calculation of the effective potential, this contribution vanishes. The second term then gives the anomalous coupling between the condensate phase and the gluon Pontryagin density, with the anomaly coefficient \(C_g=\sum_f2n_fT(r_f)\).

Independently of the fermion condensate, the QCD Lagrangian admits a topological term
\begin{equation}
   \mathcal L_{\rm top}^{\rm QCD} =\theta_{\rm QCD}\frac{\alpha_s}{8\pi} G_{\mu\nu}^a\widetilde G^{a\mu\nu}, 
\end{equation}
where \(\theta_{\rm QCD}\) is the QCD vacuum angle. Under an axial rotation, the phases of the quark masses contribute to the coefficient of this term through the chiral anomaly. The condensate introduces an additional dynamical contribution \(C_g\theta(x)\). Writing \(\theta(x)=\theta_0+a(x)/F_\theta\) and absorbing all constant contributions into \(\bar\theta_{\rm QCD}\), we obtain
\begin{equation}
    {\cal L}_{\rm top}
    =\frac{\alpha_s}{8\pi}
      \left(\bar\theta_{\rm QCD}+C_g\frac{a}{F_\theta}\right)
      G^b_{\mu\nu}\widetilde G^{b\mu\nu}.
    \label{eq:gap_axion_top}
\end{equation}
Assuming that the condensate phase provides an additional physical degree of freedom beyond the ordinary QCD mesons, we can treat the axion field as a background that shifts the QCD vacuum angle to \(\Theta=\bar\theta_{\rm QCD}+C_g a/F_\theta\). If the low-energy QCD dynamics are otherwise unchanged, nonperturbative QCD effects generate the standard axion potential, which at zero temperature and leading order in two-flavor chiral perturbation theory reads~\cite{DiLuzioEtAl2020,GrilliDiCortona2016}
\begin{equation}
 V_{\rm QCD}(\Theta)=m_\pi^2 f_\pi^2
 \left[1-\sqrt{1-\frac{4z}{(1+z)^2}\sin^2(\Theta/2)}\right],
 \label{eq:gap_chiral_axion_potential}
\end{equation}
where $\Theta=\bar\theta_{\rm QCD}+C_g a/F_\theta$, $z=m_u/m_d$,
and we have set $V_{\rm QCD}(0)=0$. If QCD is the only source of
explicit breaking, minimizing with respect to $a$ sets $\Theta=0$
modulo $2\pi$. In the limit $f_a\gg f_\pi$, the curvature at this
minimum determines the axion mass. Using $f_a=F_\theta/|C_g|$
and Eq.~\eqref{eq:gap_angular_scale}, we obtain
\begin{equation}
    m_a^2=\frac{\chi_{\rm QCD}}{f_a^2} =\frac{C_g^2\Phi_0}{Z_0\rho_0^2}\,\chi_{\rm QCD},
    \label{eq:gap_axion_susceptibility}
\end{equation}
where
\begin{equation}
    \chi_{\rm QCD}=m_\pi^2 f_\pi^2\frac{z}{(1+z)^2},
\end{equation} 
is the curvature of the QCD vacuum energy density with respect to $\Theta$ at $\Theta=0$, calculated at leading order. In the present effective theory, both the NJL potential and the scalaron coupling are independent of the condensate phase and therefore leave the QCD minimum unchanged. Any additional source of explicit Peccei--Quinn symmetry breaking must be sufficiently suppressed or aligned with the QCD minimum to satisfy the experimental bound \(|\langle\Theta\rangle|\lesssim10^{-10}\)~\cite{DiLuzioEtAl2020}.

The dynamical origin of a composite axion from fermion condensation was previously explored in Ref.~\cite{KimCompositeAxion1985}, where an additional confining gauge interaction induces spontaneous chiral symmetry breaking. In our framework, the torsion-induced four-fermion interaction provides a possible gravitational origin for the condensate, whose radial and angular excitations give rise to a Higgs-like scalar and an axion-like pseudoscalar, respectively.

Whether an electroweak and flavor embedding of this condensate can reproduce the weak scale, the observed Higgs mass and couplings, and the quark mass spectrum while retaining a QCD axion with an allowed decay constant remains open.  We leave the choice of fermion channels and the
quantitative test of such an embedding to future work.

\subsection{Effective Chern--Simons gravity}
\label{subsec:condensate_cs}

We now evaluate the fermion partition function in
Eq.~\eqref{eq:gap_phase_partition} on a fixed curved background
with $G_\mu^a=0$. To determine $\langle P_f\rangle_g$ in
Eq.~\eqref{eq:gap_phase_insertion}, we use the axial Ward identity
at $\theta=0$, which includes the mixed axial--gravitational
anomaly~\cite{EmaMukaidaNakayama2022},
\begin{equation}
 \nabla_\mu\langle j_{5f}^\mu\rangle_g
 =2m_f\langle P_f\rangle_g+\frac{d_f}{192\pi^2}\,\mathcal{P},
 \label{eq:gap_grav_ward}
\end{equation}
where $d_f$ counts the internal degrees of freedom of each Dirac
species, and $\mathcal{P}\equiv R\widetilde R$ is the gravitational Pontryagin density given by
\[
 \mathcal{P}=\tfrac12\varepsilon^{\mu\nu\alpha\beta}
 R_{\mu\nu\rho\sigma}R_{\alpha\beta}{}^{\rho\sigma},
 \qquad \varepsilon^{0123}=1/\sqrt{-g}.
\]
Substituting Eq.~\eqref{eq:gap_grav_ward} into
Eq.~\eqref{eq:gap_phase_insertion}, we obtain
\begin{equation}
    \left.\frac{1}{\sqrt{-g}}\frac{\delta\Gamma_\psi}{\delta\theta(x)}\right|_{\theta=0}=-\frac12\sum_f n_f\nabla_\mu\langle j_{5f}^\mu\rangle_g +\frac{\mathcal{P}}{384\pi^2}\sum_f n_f d_f .\label{eq:gap_grav_response}
\end{equation}
As in the axion calculation, the first term gives a derivative
coupling to the axial currents upon integration by parts, and the
second term gives the following dynamical Chern--Simons interaction
at linear order in $\theta(x)$~\cite{AlexanderYunes2009},
\begin{equation}
 \Delta S_{\rm CS}=\frac{C_{\rm grav}}{384\pi^2}
      \int d^4x\,\sqrt{-g}\,\theta(x)\,\mathcal{P},
 \label{eq:condensate_cs}
\end{equation}
where $C_{\rm grav}=\sum_f n_f d_f$. Near the vacuum the angular fluctuation is $\delta\theta=a/F_\theta$ as in Eq.~\eqref{eq:gap_angular_scale}. 

In four dimensions $\mathcal{P}$ can equally be written as the contraction
of the Weyl tensor with its dual, so $\sqrt{-g}\,\mathcal{P}$ is invariant
under the Jordan--Einstein rescaling.  A constant $\theta$ multiplies a
topological term and gives no bulk metric correction.  On a homogeneous
and isotropic background the Weyl tensor vanishes, so the interaction
also gives no source in the background phase or Friedmann equations.
The kinetic energy of a rolling phase still contributes to the expansion.
Since $\theta$ and $\mathcal{P}$ are both pseudoscalars, a rolling
background can select a handedness for tensor perturbations.  The two
circular polarizations can then acquire different amplitudes during
inflation~\cite{LueWangKamionkowski1999}.  The
constant-phase radial trajectory considered above has no such
helicity asymmetry from Eq.~\eqref{eq:condensate_cs}.

With both backgrounds present, the terms fixed by the color and
gravitational anomalies of the surviving phase combine to give
\begin{equation}
 \Delta\mathcal L_{\rm eff}
 =\theta\left[
 \frac{\alpha_s C_g}{8\pi}G^a_{\mu\nu}\widetilde G^{a\mu\nu}
 +\frac{C_{\rm grav}}{384\pi^2}
 R_{\mu\nu\rho\sigma}\widetilde R^{\mu\nu\rho\sigma}
 \right].
 \label{eq:condensate_anomaly_combined}
\end{equation}
Thus, the angular mode of the fermion condensate naturally couples to both the gauge and gravitational sectors through quantum anomalies. These couplings emerge from the underlying fermionic theory without being introduced by hand and may give rise to parity-violating phenomena in both sectors when the condensate phase evolves dynamically.

\section{Conclusions}
\label{sec:conc}
\noindent 
We have studied a phenomenological effective theory coupling
scalaron inflation to the radial mode of an NJL fermion condensate,
motivated by torsion-induced four-fermion interactions in
Einstein--Cartan--Holst gravity. Within the restricted
$f(R_{\rm eff})$ matching ansatz, the curvature-squared term fixes
a nonminimal coupling $R\rho^2$ and a quartic interaction $\rho^4$.
The required four-fermion strength and the coefficient $\alpha_R$
are effective inputs, whose microscopic matching remains open.
Along a constant-phase trajectory, the scalaron and radial mode
define a two-field system. The numerical illustration uses its
constrained stationary-valley reduction; the condensate transition
and perturbation transfer through the critical region require
further dynamical analysis.

We conclude by highlighting several open questions and possible
extensions of the present work.

The chirally symmetric NJL potential is independent of the condensate
phase $\theta$, whose fluctuations about a parity-even vacuum define
an axion-like pseudoscalar. If this mode survives electroweak symmetry
breaking and carries a Peccei--Quinn charge with a nonzero color
anomaly, QCD generates the phase potential in
Eq.~\eqref{eq:gap_chiral_axion_potential}. An important open question
is whether the Higgs-like and axion-like modes can be embedded in a
theory that reproduces the observed Higgs couplings and realizes the
QCD axion.

An interesting feature of the present model is that both the NJL
potential and the scalaron coupling preserve the axial symmetry of
the condensate. Consequently, the gravitational sector can modify
the scale of spontaneous axial symmetry breaking without shifting
the minimum of the QCD-induced axion potential within the present
approximation. This suggests a possible connection between the
gravitational origin of fermion condensation and the Peccei--Quinn
mechanism. A quantitative assessment of its implications for the
strong $CP$ problem and axion phenomenology requires a microscopic
identification of the fermion content, a nonvanishing color anomaly,
and sufficient protection against additional sources of explicit
axial symmetry breaking.

A mixed axial--gravitational anomaly of the surviving current would
also generate the dynamical Chern--Simons coupling
$\theta R\widetilde R$. If the phase rolls during inflation, this
interaction can give the two helicities of primordial gravitational
waves different amplitudes~\cite{AlexanderYunes2009}. It would be
interesting to quantify this helicity asymmetry and investigate
possible parity-odd signatures in primordial bispectra involving
tensor modes.

Beyond inflation, the radial and angular excitations of the
condensate may provide a possible connection to the dark sector.
In particular, a sufficiently long-lived radial excitation could
serve as a dark matter candidate, while an ultralight angular mode
could contribute to dynamical dark energy. Such an extension may
offer a unified description of inflation, dark matter, and dark
energy within a common framework of fermion condensation.

Finally, the interplay between fermion condensation and spacetime
geometry may have important implications for late-time cosmic
acceleration and the Hubble tension. In Ref.~\cite{Liu:2026}, the
authors investigated a scenario in which NJL fermion condensation,
together with the geometric backreaction associated with cosmic
structure formation, gives rise to dynamical dark energy. The
coupling of fermion condensation to gravitational degrees of freedom
in both scenarios suggests a possible common origin of early- and
late-time cosmic acceleration. In particular, an intriguing question
is whether the out-of-equilibrium dynamics of the condensate and
the gravitational sector can provide a unified description of
inflation and dark energy, and whether the resulting expansion
history can alleviate the Hubble tension.

%\nocite{*}

%\bibliographystyle{hunsrt}
% Revised and newly added bibliography entries are marked in blue.
%\makeatletter
%\let\arxivoriginalbibitem\bibitem
%\renewcommand{\bibitem}[2][]{%
  %\bibitem@fin\let\@bibstop\@undefined
  %\color{black}%
  %\ifnum\pdfstrcmp{#2}{ACTDR6:2025}=0\color{blue}\fi
  %\ifnum\pdfstrcmp{#2}{Alexander:2026jlo}=0\color{blue}\fi
  %\ifnum\pdfstrcmp{#2}{STAROBINSKY198099}=0\color{blue}\fi
  %\arxivoriginalbibitem[#1]{#2}}
%\makeatother
\bibliography{References}

@article{ACTDR6:2025,
  author = {{ACT Collaboration}},
  title = {{The Atacama Cosmology Telescope: DR6 Constraints on Extended Cosmological Models}},
  year = {2025},
  eprint = {2503.14454},
  archivePrefix = {arXiv},
  primaryClass = {astro-ph.CO}
}

@article{PhysRevD.73.044013,
  title = {Physical effects of the Immirzi parameter in loop quantum gravity},
  author = {Perez, Alejandro and Rovelli, Carlo},
  journal = {Phys. Rev. D},
  volume = {73},
  issue = {4},
  pages = {044013},
  numpages = {3},
  year = {2006},
  month = {Feb},
  publisher = {American Physical Society},
  doi = {10.1103/PhysRevD.73.044013},
  url = {https://link.aps.org/doi/10.1103/PhysRevD.73.044013}
}

@misc{Liu:2026,
  author = {Liu, Jinglong and Manton, Tucker and Cai, Yifu and Marciano, Antonino},
  title = {Phantom crossing with fermion condensate dark energy and out-of-equilibrium dynamics},
  note = {Manuscript in preparation},
  year = {2026}
}

@article{Planck:2018vyg,
    author = "Aghanim, N. and others",
    collaboration = "Planck",
    title = "{Planck 2018 results. VI. Cosmological parameters}",
    eprint = "1807.06209",
    archivePrefix = "arXiv",
    primaryClass = "astro-ph.CO",
    doi = "10.1051/0004-6361/201833910",
    journal = "Astron. Astrophys.",
    volume = "641",
    pages = "A6",
    year = "2020",
    note = "[Erratum: Astron.Astrophys. 652, C4 (2021)]"
}

@article{Addazi:2017qus,
    author = "Addazi, Andrea and Chen, Pisin and Marciano, Antonino",
    title = "{Emergent inflation from a Nambu{\textendash}Jona-Lasinio mechanism in gravity with non-dynamical torsion}",
    eprint = "1712.04848",
    archivePrefix = "arXiv",
    primaryClass = "gr-qc",
    doi = "10.1140/epjc/s10052-019-6803-7",
    journal = "Eur. Phys. J. C",
    volume = "79",
    number = "4",
    pages = "297",
    year = "2019"
}

@article{Alexander:2025whu,
    author = "Alexander, Stephon and Chen, Pisin and Liu, Jinglong and Marciano, Antonino and Sasaki, Misao and Su, Xuan-Lin",
    title = "{Hybrid inflation from fermion condensation}",
    eprint = "2509.25290",
    archivePrefix = "arXiv",
    primaryClass = "gr-qc",
    doi = "10.1016/j.physletb.2026.140193",
    journal = "Phys. Lett. B",
    volume = "873",
    pages = "140193",
    year = "2026"
}

@misc{Alexander:2026jlo,
  author        = "Alexander, Stephon and Chen, Pisin and Liu, Jinglong and Marciano, Antonino and Sasaki, Misao and Su, Xuan-Lin",
  title         = "{Fermion Condensate Inflation, Dynamical Waterfall Mechanism and Primordial Black Holes}",
  eprint        = "2604.21535",
  archivePrefix = "arXiv",
  primaryClass  = "hep-th",
  reportNumber  = "YITP-26-38",
  month         = apr,
  year          = "2026"
}

@article{STAROBINSKY198099,
title = {A new type of isotropic cosmological models without singularity},
journal = {Physics Letters B},
volume = {91},
number = {1},
pages = {99-102},
year = {1980},
issn = {0370-2693},
doi = {https://doi.org/10.1016/0370-2693(80)90670-X},
url = {https://www.sciencedirect.com/science/article/pii/037026938090670X},
author = {A.A. Starobinsky}
}

@article{Gundhi:2018wyz,
    author = "Gundhi, Anirudh and Steinwachs, Christian F.",
    title = "{Scalaron-Higgs inflation}",
    eprint = "1810.10546",
    archivePrefix = "arXiv",
    primaryClass = "hep-th",
    reportNumber = "FR-PHENO-2018-013",
    doi = "10.1016/j.nuclphysb.2020.114989",
    journal = "Nucl. Phys. B",
    volume = "954",
    pages = "114989",
    year = "2020"
}

@article{NambuJonaLasinio1961,
    author = {Nambu, Y. and Jona-Lasinio, G.},
    title = {Dynamical Model of Elementary Particles Based on an Analogy with Superconductivity. {I}},
    journal = {Phys. Rev.}, volume = {122}, pages = {345--358}, year = {1961},
    doi = {10.1103/PhysRev.122.345}
}

@article{BardeenHillLindner1990,
    author = {Bardeen, William A. and Hill, Christopher T. and Lindner, Manfred},
    title = {Minimal dynamical symmetry breaking of the standard model},
    journal = {Phys. Rev. D}, volume = {41}, pages = {1647--1660}, year = {1990},
    doi = {10.1103/PhysRevD.41.1647}
}

@article{PecceiQuinn1977,
    author = {Peccei, R. D. and Quinn, Helen R.},
    title = {{CP} Conservation in the Presence of Pseudoparticles},
    journal = {Phys. Rev. Lett.}, volume = {38}, pages = {1440--1443}, year = {1977},
    doi = {10.1103/PhysRevLett.38.1440}
}

@article{WeinbergAxion1978,
    author = {Weinberg, Steven},
    title = {A New Light Boson?},
    journal = {Phys. Rev. Lett.}, volume = {40}, pages = {223--226}, year = {1978},
    doi = {10.1103/PhysRevLett.40.223}
}

@article{WilczekAxion1978,
    author = {Wilczek, Frank},
    title = {Problem of Strong {$P$} and {$T$} Invariance in the Presence of Instantons},
    journal = {Phys. Rev. Lett.}, volume = {40}, pages = {279--282}, year = {1978},
    doi = {10.1103/PhysRevLett.40.279}
}

@article{KimCompositeAxion1985,
    author = {Kim, Jihn E.},
    title = {Composite invisible axion},
    journal = {Phys. Rev. D}, volume = {31}, pages = {1733--1735}, year = {1985},
    doi = {10.1103/PhysRevD.31.1733}
}

@article{GrilliDiCortona2016,
    author = {{Grilli di Cortona}, Giovanni and Hardy, Edward and {Pardo Vega}, Javier and Villadoro, Giovanni},
    title = {The {QCD} axion, precisely},
    journal = {JHEP}, volume = {01}, pages = {034}, year = {2016},
    eprint = {1511.02867}, archivePrefix = {arXiv}, primaryClass = {hep-ph},
    doi = {10.1007/JHEP01(2016)034}
}

@article{Guth:1980zm,
    author = "Guth, Alan H.",
    title = "{The Inflationary Universe: A Possible Solution to the Horizon and Flatness Problems}",
    doi = "10.1103/PhysRevD.23.347",
    journal = "Phys. Rev. D",
    volume = "23",
    pages = "347--356",
    year = "1981"
}

@article{Linde:1981mu,
    author = "Linde, Andrei D.",
    title = "{A New Inflationary Universe Scenario: A Possible Solution of the Horizon, Flatness, Homogeneity, Isotropy and Primordial Monopole Problems}",
    doi = "10.1016/0370-2693(82)91219-9",
    journal = "Phys. Lett. B",
    volume = "108",
    pages = "389--393",
    year = "1982"
}

@article{Albrecht:1982wi,
    author = "Albrecht, Andreas and Steinhardt, Paul J.",
    title = "{Cosmology for Grand Unified Theories with Radiatively Induced Symmetry Breaking}",
    doi = "10.1103/PhysRevLett.48.1220",
    journal = "Phys. Rev. Lett.",
    volume = "48",
    pages = "1220--1223",
    year = "1982"
}

@article{Linde:1983gd,
    author = "Linde, Andrei D.",
    title = "{Chaotic Inflation}",
    doi = "10.1016/0370-2693(83)90611-7",
    journal = "Phys. Lett. B",
    volume = "129",
    pages = "177--181",
    year = "1983"
}

@article{Mukhanov:1981xt,
    author = "Mukhanov, Viatcheslav F. and Chibisov, G. V.",
    title = "{Quantum Fluctuations and a Nonsingular Universe}",
    journal = "JETP Lett.",
    volume = "33",
    pages = "532--535",
    year = "1981"
}

@article{Hawking:1982cz,
    author = "Hawking, S. W.",
    title = "{The Development of Irregularities in a Single Bubble Inflationary Universe}",
    doi = "10.1016/0370-2693(82)90373-2",
    journal = "Phys. Lett. B",
    volume = "115",
    pages = "295--297",
    year = "1982"
}

@article{Starobinsky:1982ee,
    author = "Starobinsky, Alexei A.",
    title = "{Dynamics of Phase Transition in the New Inflationary Universe Scenario and Generation of Perturbations}",
    doi = "10.1016/0370-2693(82)00541-X",
    journal = "Phys. Lett. B",
    volume = "117",
    pages = "175--178",
    year = "1982"
}

@article{Guth:1982ec,
    author = "Guth, Alan H. and Pi, S. Y.",
    title = "{Fluctuations in the New Inflationary Universe}",
    doi = "10.1103/PhysRevLett.49.1110",
    journal = "Phys. Rev. Lett.",
    volume = "49",
    pages = "1110--1113",
    year = "1982"
}

@article{Planck:2018jri,
    author = "Akrami, Y. and others",
    collaboration = "Planck",
    title = "{Planck 2018 results. X. Constraints on inflation}",
    eprint = "1807.06211",
    archivePrefix = "arXiv",
    primaryClass = "astro-ph.CO",
    doi = "10.1051/0004-6361/201833887",
    journal = "Astron. Astrophys.",
    volume = "641",
    pages = "A10",
    year = "2020"
}

@article{BICEP:2021xfz,
    author = "Ade, P. A. R. and others",
    collaboration = "BICEP, Keck",
    title = "{Improved Constraints on Primordial Gravitational Waves using Planck, WMAP, and BICEP/Keck Observations through the 2018 Observing Season}",
    eprint = "2110.00483",
    archivePrefix = "arXiv",
    primaryClass = "astro-ph.CO",
    doi = "10.1103/PhysRevLett.127.151301",
    journal = "Phys. Rev. Lett.",
    volume = "127",
    number = "15",
    pages = "151301",
    year = "2021"
}

@article{DeFelice:2010aj,
    author = "De Felice, Antonio and Tsujikawa, Shinji",
    title = "{$f(R)$ theories}",
    eprint = "1002.4928",
    archivePrefix = "arXiv",
    primaryClass = "gr-qc",
    doi = "10.12942/lrr-2010-3",
    journal = "Living Rev. Rel.",
    volume = "13",
    pages = "3",
    year = "2010"
}

@article{Bezrukov:2007ep,
    author = "Bezrukov, Fedor L. and Shaposhnikov, Mikhail",
    title = "{The Standard Model Higgs boson as the inflaton}",
    eprint = "0710.3755",
    archivePrefix = "arXiv",
    primaryClass = "hep-th",
    doi = "10.1016/j.physletb.2007.11.072",
    journal = "Phys. Lett. B",
    volume = "659",
    pages = "703--706",
    year = "2008"
}

@article{Kallosh:2013tua,
    author = "Kallosh, Renata and Linde, Andrei and Roest, Diederik",
    title = "{Universal Attractor for Inflation at Strong Coupling}",
    eprint = "1310.3950",
    archivePrefix = "arXiv",
    primaryClass = "hep-th",
    doi = "10.1103/PhysRevLett.112.011303",
    journal = "Phys. Rev. Lett.",
    volume = "112",
    number = "1",
    pages = "011303",
    year = "2014"
}

@article{Galante:2014ifa,
    author = "Galante, Mario and Kallosh, Renata and Linde, Andrei and Roest, Diederik",
    title = "{Unity of Cosmological Inflation Attractors}",
    eprint = "1412.3797",
    archivePrefix = "arXiv",
    primaryClass = "hep-th",
    doi = "10.1103/PhysRevLett.114.141302",
    journal = "Phys. Rev. Lett.",
    volume = "114",
    number = "14",
    pages = "141302",
    year = "2015"
}

@article{Barvinsky:1993zg,
    author = "Barvinsky, A. O. and Kamenshchik, A. Yu. and Karmazin, I. P.",
    title = "{The renormalization group for nonrenormalizable theories: Einstein gravity with a scalar field}",
    eprint = "gr-qc/9302007",
    archivePrefix = "arXiv",
    doi = "10.1103/PhysRevD.48.3677",
    journal = "Phys. Rev. D",
    volume = "48",
    pages = "3677--3694",
    year = "1993"
}

@article{Steinwachs:2011zs,
    author = "Steinwachs, Christian F. and Kamenshchik, Alexander Yu.",
    title = "{One-loop divergences for gravity non-minimally coupled to a multiplet of scalar fields: calculation in the Jordan frame. I. The main results}",
    eprint = "1101.5047",
    archivePrefix = "arXiv",
    primaryClass = "gr-qc",
    doi = "10.1103/PhysRevD.84.024026",
    journal = "Phys. Rev. D",
    volume = "84",
    pages = "024026",
    year = "2011"
}

@article{Burgess:2009ea,
    author = "Burgess, C. P. and Lee, Hyun Min and Trott, Michael",
    title = "{Power-counting and the Validity of the Classical Approximation During Inflation}",
    eprint = "0902.4465",
    archivePrefix = "arXiv",
    primaryClass = "hep-ph",
    doi = "10.1088/1126-6708/2009/09/103",
    journal = "JHEP",
    volume = "09",
    pages = "103",
    year = "2009"
}

@article{Barbon:2009ya,
    author = "Barb{\'o}n, J. L. F. and Espinosa, J. R.",
    title = "{On the Naturalness of Higgs Inflation}",
    eprint = "0903.0355",
    archivePrefix = "arXiv",
    primaryClass = "hep-ph",
    doi = "10.1103/PhysRevD.79.081302",
    journal = "Phys. Rev. D",
    volume = "79",
    pages = "081302",
    year = "2009"
}

@article{Salvio:2015kka,
    author = "Salvio, Alberto and Mazumdar, Anupam",
    title = "{Classical and Quantum Initial Conditions for Higgs Inflation}",
    eprint = "1506.07520",
    archivePrefix = "arXiv",
    primaryClass = "hep-ph",
    doi = "10.1016/j.physletb.2015.09.020",
    journal = "Phys. Lett. B",
    volume = "750",
    pages = "194--200",
    year = "2015"
}

@article{Ema:2017rqn,
    author = "Ema, Yohei",
    title = "{Higgs Scalaron Mixed Inflation}",
    eprint = "1701.07665",
    archivePrefix = "arXiv",
    primaryClass = "hep-ph",
    doi = "10.1016/j.physletb.2017.04.060",
    journal = "Phys. Lett. B",
    volume = "770",
    pages = "403--411",
    year = "2017"
}

@article{He:2018gyf,
    author = "He, Minxi and Starobinsky, Alexei A. and Yokoyama, Jun'ichi",
    title = "{Inflation in the mixed Higgs-$R^2$ model}",
    eprint = "1804.00409",
    archivePrefix = "arXiv",
    primaryClass = "astro-ph.CO",
    doi = "10.1088/1475-7516/2018/05/064",
    journal = "JCAP",
    volume = "05",
    pages = "064",
    year = "2018"
}

@article{Gorbunov:2018llf,
    author = "Gorbunov, Dmitry and Tokareva, Anna",
    title = "{Scalaron the healer: removing the strong-coupling in the Higgs- and Higgs-dilaton inflations}",
    eprint = "1807.02392",
    archivePrefix = "arXiv",
    primaryClass = "hep-ph",
    doi = "10.1016/j.physletb.2018.11.015",
    journal = "Phys. Lett. B",
    volume = "788",
    pages = "37--41",
    year = "2019"
}

@article{Ema:2019fdd,
    author = "Ema, Yohei",
    title = "{Dynamical Emergence of Scalaron in Higgs Inflation}",
    eprint = "1907.00993",
    archivePrefix = "arXiv",
    primaryClass = "hep-ph",
    doi = "10.1088/1475-7516/2019/09/027",
    journal = "JCAP",
    volume = "09",
    pages = "027",
    year = "2019"
}

@article{Channuie:2011rq,
    author = "Channuie, Phongpichit and J{\o}rgensen, Jakob Jark and Sannino, Francesco",
    title = "{Minimal Composite Inflation}",
    eprint = "1102.2898",
    archivePrefix = "arXiv",
    primaryClass = "hep-ph",
    doi = "10.1088/1475-7516/2011/05/007",
    journal = "JCAP",
    volume = "05",
    pages = "007",
    year = "2011"
}

@article{Inagaki:2015fva,
    author = "Inagaki, Tomohiro and Odintsov, Sergei D. and Sakamoto, Hiroki",
    title = "{Gauged Nambu-Jona-Lasinio inflation}",
    eprint = "1509.03738",
    archivePrefix = "arXiv",
    primaryClass = "hep-th",
    doi = "10.1007/s10509-015-2584-0",
    journal = "Astrophys. Space Sci.",
    volume = "360",
    number = "2",
    pages = "67",
    year = "2015"
}

@article{EmaMukaidaNakayama2022,
    author = "Ema, Yohei and Mukaida, Kyohei and Nakayama, Kazunori",
    title = "{Scalar field couplings to quadratic curvature and decay into gravitons}",
    journal = "JHEP",
    volume = "05",
    pages = "087",
    year = "2022",
    doi = "10.1007/JHEP05(2022)087",
    eprint = "2112.12774",
    archivePrefix = "arXiv",
    primaryClass = "hep-ph"
}

@article{AlexanderYunes2009,
    author = "Alexander, Stephon and Yunes, Nicolas",
    title = "{Chern--Simons modified general relativity}",
    journal = "Phys. Rept.",
    volume = "480",
    pages = "1--55",
    year = "2009",
    doi = "10.1016/j.physrep.2009.07.002",
    eprint = "0907.2562",
    archivePrefix = "arXiv",
    primaryClass = "hep-th"
}

@article{LueWangKamionkowski1999,
    author = "Lue, Arthur and Wang, Limin and Kamionkowski, Marc",
    title = "{Cosmological signature of new parity-violating interactions}",
    journal = "Phys. Rev. Lett.",
    volume = "83",
    pages = "1506--1509",
    year = "1999",
    doi = "10.1103/PhysRevLett.83.1506",
    eprint = "astro-ph/9812088",
    archivePrefix = "arXiv"
}

@article{Domenech:2015qoa,
    author = "Dom{\`e}nech, Guillem and Sasaki, Misao",
    title = "{Conformal Frame Dependence of Inflation}",
    eprint = "1501.07699",
    archivePrefix = "arXiv",
    primaryClass = "gr-qc",
    reportNumber = "YITP-15-6",
    doi = "10.1088/1475-7516/2015/04/022",
    journal = "JCAP",
    volume = "04",
    pages = "022",
    year = "2015"
}

@article{ChibaYamaguchi2013,
    author = "Chiba, Takeshi and Yamaguchi, Masahide",
    title = "{Conformal-Frame (In)dependence of Cosmological Observations in Scalar-Tensor Theory}",
    eprint = "1308.1142",
    archivePrefix = "arXiv",
    primaryClass = "gr-qc",
    doi = "10.1088/1475-7516/2013/10/040",
    journal = "JCAP",
    volume = "10",
    pages = "040",
    year = "2013"
}

@article{Duff1994Weyl,
    author = "Duff, M. J.",
    title = "{Twenty years of the Weyl anomaly}",
    journal = "Class. Quant. Grav.",
    volume = "11",
    pages = "1387--1404",
    year = "1994",
    doi = "10.1088/0264-9381/11/6/004",
    eprint = "hep-th/9308075",
    archivePrefix = "arXiv"
}

@article{AlhoCarloniUggla2016,
    author = "Alho, Artur and Carloni, Sante and Uggla, Claes",
    title = "{On dynamical systems approaches and methods in $f(R)$ cosmology}",
    journal = "JCAP",
    volume = "08",
    pages = "064",
    year = "2016",
    doi = "10.1088/1475-7516/2016/08/064",
    eprint = "1607.05715",
    archivePrefix = "arXiv",
    primaryClass = "gr-qc"
}

@article{GottloberMullerStarobinsky1991,
    author = {Gottl{\"o}ber, S. and M{\"u}ller, V. and Starobinsky, A. A.},
    title = "{Analysis of inflation driven by a scalar field and a curvature-squared term}",
    journal = "Phys. Rev. D",
    volume = "43",
    pages = "2510--2520",
    year = "1991",
    doi = "10.1103/PhysRevD.43.2510"
}

@article{ProkopecWeenink2013,
    author = "Prokopec, Tomislav and Weenink, Jan",
    title = "{Frame independent cosmological perturbations}",
    journal = "JCAP",
    volume = "09",
    pages = "027",
    year = "2013",
    doi = "10.1088/1475-7516/2013/09/027",
    eprint = "1304.6737",
    archivePrefix = "arXiv",
    primaryClass = "gr-qc"
}

@article{DiLuzioEtAl2020,
    author = {Di Luzio, Luca and Giannotti, Maurizio and Nardi, Enrico and Visinelli, Luca},
    title = {The landscape of {QCD} axion models},
    journal = {Phys. Rept.},
    volume = {870},
    pages = {1--117},
    year = {2020},
    doi = {10.1016/j.physrep.2020.06.002},
    eprint = {2003.01100},
    archivePrefix = {arXiv},
    primaryClass = {hep-ph}
}

@book{BirrellDavies1982,
  author    = {Birrell, N. D. and Davies, P. C. W.},
  title     = {Quantum Fields in Curved Space},
  series    = {Cambridge Monographs on Mathematical Physics},
  publisher = {Cambridge University Press},
  address   = {Cambridge},
  year      = {1982},
  doi       = {10.1017/CBO9780511622632}
}

@article{Codello:2008vh,
    author = "Codello, Alessandro and Percacci, Roberto and Rahmede, Christoph",
    title = "{Investigating the Ultraviolet Properties of Gravity with a Wilsonian Renormalization Group Equation}",
    eprint = "0805.2909",
    archivePrefix = "arXiv",
    primaryClass = "hep-th",
    doi = "10.1016/j.aop.2008.08.008",
    journal = "Annals Phys.",
    volume = "324",
    pages = "414--469",
    year = "2009"
}
%\let\bibitem\arxivoriginalbibitem
%\color{black}

\end{document}